\documentclass[10pt]{article}
\pdfoutput=1
\usepackage[T1]{fontenc}
\usepackage{lmodern}
\usepackage[letterpaper,margin=1in]{geometry}
\usepackage{amsmath,amssymb,mathtools,bm}
\usepackage{tikz}
\usepackage{float}
\usepackage{placeins}
\usetikzlibrary{decorations.pathmorphing,arrows.meta,calc}
\usepackage{cite}
\usepackage[colorlinks=true,linkcolor=blue,citecolor=blue,urlcolor=blue,pdfstartview=FitH]{hyperref}

\numberwithin{equation}{section}
\newcommand{\gH}{g_{\rm HLS}}
\newcommand{\Tr}{\operatorname{Tr}}
\newcommand{\tr}{\operatorname{tr}}
\newcommand{\ad}{\operatorname{ad}}
\newcommand{\Db}{\bar D}
\newcommand{\Fb}{\bar F}
\newcommand{\Bb}{\bar B}
\newcommand{\one}{{\rm 1\kern-0.27em l}}
\newcommand{\h}{\mathfrak h}
\newcommand{\kk}{\mathfrak k}
\newcommand{\g}{\mathfrak g}
\newcommand{\K}{\mathsf K}
\newcommand{\T}{\mathsf T}
\newcommand{\cD}{\mathcal D}
\newcommand{\cM}{\mathcal M}
\newcommand{\cN}{\mathcal N}
\newcommand{\cF}{\mathcal F}
\newcommand{\cL}{\mathcal L}
\newcommand{\cI}{\mathcal I}
\newcommand{\xih}{\hat\xi}
\newcommand{\dd}{\mathrm d}
\newcommand{\aperp}{\hat\alpha_{\perp}}
\newcommand{\apar}{\hat\alpha_{\parallel}}
\newcommand{\Gfirst}{\Gamma^{(1)}_{\rm 1st}}
\newcommand{\Gsecond}{\Gamma^{(1)}_{\rm 2nd}}

\tikzset{
  aux/.style={double, double distance=2.2pt, line width=0.5pt},
  vec/.style={decorate, decoration={snake, amplitude=1.5pt, segment length=7pt}, line width=0.6pt},
  sca/.style={dashed, line width=0.6pt},
  vtx/.style={circle, fill, inner sep=1.1pt},
  bgd/.style={circle, draw, fill=white, inner sep=2.3pt},
}

\hypersetup{pdftitle={First-Order Hidden Local Symmetry Beyond the Classical Level},pdfauthor={Hasnat Mohammad Nayeem, M. Arshad Momen, Md Tanjib Atique Khan}}

\begin{document}

\begin{center}
{\Large\bfseries First-Order Hidden Local Symmetry Beyond the Classical Level\par}
\vspace{1.2em}
{\large Hasnat Mohammad Nayeem$^{1}$, M.~Arshad Momen$^{2}$, and Md Tanjib Atique Khan$^{1}$\par}
\vspace{0.8em}
$^{1}$Department of Theoretical Physics, University of Dhaka,\\
Dhaka 1000, Bangladesh\\[0.5em]
$^{2}$Department of Physical Sciences, Independent University Bangladesh,\\
Bashundhara R/A, Dhaka 1229, Bangladesh\\[0.6em]
{\small Emails: \href{mailto:hmdnayeem2001@gmail.com}{hmdnayeem2001@gmail.com}; \href{mailto:arshad@iub.edu.bd}{arshad@iub.edu.bd}; \href{mailto:tanjib@du.ac.bd}{tanjib@du.ac.bd}}
\end{center}

\vspace{0.8em}
\begin{center}
\begin{minipage}{0.83\textwidth}
{\centering\small\bfseries Abstract\par}\vspace{0.4em}
\small
In hidden local symmetry (HLS), the gauge kinetic term can be written in first-order form with an auxiliary antisymmetric tensor $B_{\mu\nu}$. We show that this form is equivalent to the second-order one at the quantum level. Integrating out $B_{\mu\nu}$ in the gauge-fixed path integral, we find that the generating functionals agree to all orders in $\hbar$ up to a constant, for a suitable measure and regulator. At one loop, the auxiliary field mixes only with the vector fluctuation, and eliminating it reproduces the second-order vector operator, so the effective actions coincide off shell for any background, dimension and gauge choice. Both formulations thus have the same one-loop divergences and beta functions, and a single renormalization of the HLS coupling.
\end{minipage}
\end{center}

\vspace{0.6em}

\section{Introduction}
\label{sec:intro}

Gauge theories can be formulated in a first-order or in a second-order form. In the second-order form the action is quadratic in the derivatives of the fields. In the first-order form independent auxiliary fields are introduced, and the action is linear in the derivatives~\cite{Faddeev:1988qp}. The two forms may describe the same classical dynamics, but their quantum equivalence requires a separate analysis.

The distinction has a long history in gravity. The Einstein--Hilbert action is usually written in terms of the metric alone, with the Levi-Civita connection derived from it. In the first-order, or Palatini, form the metric and the affine connection are varied independently, and the equation of motion of the connection returns the Levi-Civita connection in the absence of spinning matter~\cite{Palatini:1919}. Allowing the connection to carry torsion leads to the Einstein--Cartan theory, in which the tetrad and the spin connection are independent gauge fields~\cite{Cartan:1922,Hehl:1976}. The metric, Palatini and Einstein--Cartan formulations agree in pure gravity but generally lead to different predictions once matter is coupled~\cite{Rigouzzo:2022}.

Yang--Mills theory~\cite{Yang:1954ek} has the same two forms. In the first-order form an auxiliary antisymmetric tensor couples linearly to the field strength and replaces the quadratic kinetic term~\cite{Halpern:1977fw,Halpern:1978ik,Lavrov:2021}. In both Yang--Mills and Einstein--Hilbert theory the first-order action contains a single momentum-independent cubic vertex, which makes the first-order approach attractive for quantum calculations~\cite{Brandt:2015nxa,Brandt:2016,Brandt:2021,Frenkel:2017}.

Such formulations and their equivalence have been studied by comparing Feynman diagrams and by deriving identities among Green's functions~\cite{Brandt:2015nxa,Brandt:2016,Brandt:2020sg,McKeon:2020lqu,Brandt:2021}, and the first-order theories have been quantized with Faddeev--Popov, BRST and Batalin--Vilkovisky methods~\cite{Frenkel:2017,Brandt:2018wxe,Brandt:2024ecq,Brandt:2024ren}. Classical equivalence alone does not establish quantum equivalence: the functional measure, the gauge fixing, the Faddeev--Popov determinant and the regulator must also be controlled. With spinors, the Einstein--Cartan theory and general relativity even differ at the quantum level~\cite{Brandt:2024ecq}. One-loop counterterms of first-order Einstein--Hilbert gravity were computed in refs.~\cite{Buchbinder:1985,Alvarez:2017}, and the off-shell non-equivalence of the first- and second-order formalisms, together with the gauge and parametrization ambiguities of the one-loop counterterms, was emphasized in refs.~\cite{Kalmykov:1995,Goncalves:2018,Lavrov:2019}. In the background field method~\cite{DeWitt:1967ub,Abbott:1980hw,Abbott:1982jf}, which preserves gauge invariance at every stage, the background effective actions of the two forms of the Einstein--Hilbert theory coincide when the background connection is on shell. This was confirmed by explicit one-loop calculations in a general background gauge~\cite{Brandt:2025eq}, and a covariant treatment in the Batalin--Vilkovisky formalism has been given~\cite{MartinsFilho:2026}.

These considerations motivate our study of hidden local symmetry (HLS). The Nambu--Goldstone bosons associated with the symmetry-breaking pattern $G\to H$ are described by a nonlinear sigma model (NLSM) on the coset space $G/H$~\cite{Coleman:1969sm,Callan:1969sn,Weinberg:1978kz}. HLS~\cite{Bando:1984ej,Bando:1985rf,Bando:1987br,Harada:2003jx} introduces a local copy of $H$ and an independent gauge connection $A_\mu$. When supplied with a Yang--Mills kinetic term, this connection becomes a dynamical vector field, identified with the $\rho$ meson in chiral applications. HLS provides a systematic framework for studying vector mesons and their quantum effects, including one-loop renormalization~\cite{Harada:1992np,Tanabashi:1993sr,Harada:2000kb}.

The standard HLS action is written in the second-order formulation. An equivalent first-order representation is obtained by introducing an auxiliary antisymmetric tensor $B_{\mu\nu}$, valued in the unbroken algebra $\h$, which couples linearly to the hidden field strength. Its equation of motion is algebraic, and eliminating $B_{\mu\nu}$ recovers the usual gauge kinetic term. This is the HLS analogue of the Palatini construction. Unlike a propagating antisymmetric tensor or a BF Lagrange multiplier, $B_{\mu\nu}$ has no independent kinetic term and introduces no additional propagating degrees of freedom. The first-order form also organizes quantum calculations usefully: the vector fluctuation operator is recovered through a Gaussian integration over the auxiliary tensor, which separates the algebraic tensor sector from the differential vector operator. To our knowledge, the quantum equivalence of the two forms has not been examined for HLS, where the auxiliary field accompanies Goldstone and Stueckelberg fields, the gauge fixing must be of background-covariant $R_\zeta$ type, and the regulator is often chosen to retain power divergences~\cite{Harada:2003jx,Harada:2000kb}.

In this work, we establish the quantum equivalence of the two formulations. We first verify it at one loop using the background field method. The auxiliary tensor mixes only with the vector fluctuation, and the corresponding Schur complement reproduces the second-order vector operator, including its coupling to the background field strength. Since the ghost sectors are identical, the one-loop effective actions agree off shell for arbitrary backgrounds, spacetime dimensions and $R_\zeta$ gauge parameters. We then perform the functional Gaussian integration over $B_{\mu\nu}$ and show that its ultralocal, field-independent covariance produces only a field-independent normalization, so that the generating functionals agree to all orders in $\hbar$ under the assumptions specified below. As consequences, the two formulations have identical one-loop counterterms and beta functions. In particular, the operators $\Tr(B_{\mu\nu}B^{\mu\nu})$, $\Tr(B_{\mu\nu}F^{\mu\nu})$ and $\Tr(F_{\mu\nu}F^{\mu\nu})$ are not independent physical renormalization directions; their renormalization is governed by the single coupling $\gH$.

The paper is organized as follows. In section~\ref{sec:formulations}, we introduce the two formulations and discuss their classical relation. Section~\ref{sec:framework} develops the common gauge-fixed framework, while section~\ref{sec:equivalence} establishes the equivalence, first at one loop and then to all orders. Section~\ref{sec:conseq} discusses the renormalization consequences and the regulator dependence, and section~\ref{sec:concl} presents our conclusions and outlook. Appendix~\ref{app:conv} collects our conventions and the line conventions of the diagrams, appendix~\ref{app:gauss} gives the Gaussian integral over the auxiliary fibre, appendix~\ref{app:blocks} the explicit block operators and Feynman rules, and appendix~\ref{app:heat} a worked heat-kernel example.

\section{The two formulations}
\label{sec:formulations}

We work in $D$-dimensional flat Euclidean space without boundary. Let $G$ be a compact Lie group and $H\subset G$ a closed subgroup, with Lie algebras $\g$ and $\h$ and a reductive decomposition $\g=\h\oplus\kk$. The generators of $\h$ are Hermitian and normalized as
\begin{equation}
  [T_i,T_j]=if_{ij}{}^kT_k,\qquad \Tr(T_iT_j)=\tfrac12\delta_{ij},\qquad T_i\in\h,
  \label{eq:gens}
\end{equation}
where $i,j,k$ run over the generators of $\h$ and $N_\h\equiv\dim\h$. We use the canonically normalized hidden vector $\rho_\mu$, related to the gauge connection by $A_\mu=\gH\rho_\mu$. Its field strength and covariant derivative are
\begin{equation}
  F_{\mu\nu}=\partial_\mu\rho_\nu-\partial_\nu\rho_\mu-i\gH[\rho_\mu,\rho_\nu],\qquad
  D_\mu Y=\partial_\mu Y-i\gH[\rho_\mu,Y],
  \label{eq:Fdef}
\end{equation}
so that $[D_\mu,D_\nu]Y=-i\gH[F_{\mu\nu},Y]$. Under a local transformation $h(x)\in H_{\rm local}$, $A_\mu\to hA_\mu h^{-1}+ih\,\partial_\mu h^{-1}$ and $F_{\mu\nu}\to hF_{\mu\nu}h^{-1}$.

The HLS field is the enlarged representative $\xih=\xi(\pi)s(\sigma)$, with $s(\sigma)\in H$, transforming as $\xih\to g\,\xih\,h^{-1}(x)$~\cite{Bando:1987br,Harada:2003jx}. The HLS-covariant Maurer--Cartan form $\hat\alpha_\mu=i(\xih^{-1}\partial_\mu\xih+iA_\mu)$ decomposes into $\kk$ and $\h$ components, $\aperp{}_\mu$ and $\apar{}_\mu$. In the gauge $s(\sigma)=1$ this gives $\apar{}_\mu=\alpha_{\parallel\mu}-A_\mu$, where $\alpha_\mu=i\xi^{-1}\partial_\mu\xi=\alpha_{\perp\mu}+\alpha_{\parallel\mu}$. Further conventions are collected in appendix~\ref{app:conv}. The Euclidean second-order HLS action is~\cite{Bando:1984ej,Bando:1987br,Harada:2003jx}
\begin{equation}
  S^{(2)}_{\rm HLS}[\pi,\sigma,\rho]=\int\dd^Dx\Big[f_\pi^2\Tr\big(\aperp{}_\mu\aperp{}^\mu\big)+f_\sigma^2\Tr\big(\apar{}_\mu\apar{}^\mu\big)+\tfrac12\Tr\big(F_{\mu\nu}F^{\mu\nu}\big)\Big],
  \label{eq:S2}
\end{equation}
where the last term is the gauge kinetic term written in terms of the canonically normalized field $\rho_\mu$. The vector mass and the HLS parameter are
\begin{equation}
  m_A^2=\gH^2f_\sigma^2,\qquad a\equiv\frac{f_\sigma^2}{f_\pi^2}.
  \label{eq:mA}
\end{equation}

To formulate the theory in first-order form, we introduce an antisymmetric $\h$-valued auxiliary tensor $B_{\mu\nu}=-B_{\nu\mu}=B^i_{\mu\nu}T_i$, transforming in the adjoint representation of $H_{\rm local}$, $B_{\mu\nu}\to hB_{\mu\nu}h^{-1}$. The gauge kinetic term is traded for a linear coupling to $B_{\mu\nu}$,
\begin{equation}
  \tfrac12\Tr\big(F_{\mu\nu}F^{\mu\nu}\big)\;\longrightarrow\;
  \Tr\Big[\frac{\gH^2}{2}B_{\mu\nu}B^{\mu\nu}+i\gH B^{\mu\nu}F_{\mu\nu}\Big],
  \label{eq:rewrite}
\end{equation}
and the first-order HLS action is
\begin{equation}
  S^{(1)}_{\rm HLS}[\pi,\sigma,\rho,B]=\int\dd^Dx\Big[f_\pi^2\Tr\big(\aperp{}_\mu\aperp{}^\mu\big)+f_\sigma^2\Tr\big(\apar{}_\mu\apar{}^\mu\big)+\Tr\Big(\frac{\gH^2}{2}B_{\mu\nu}B^{\mu\nu}+i\gH B^{\mu\nu}F_{\mu\nu}\Big)\Big].
  \label{eq:S1}
\end{equation}
Both terms involving $B_{\mu\nu}$ are invariant under $H_{\rm local}$. Since $B_{\mu\nu}$ has no derivative kinetic term, it is an auxiliary field and introduces no independent propagating degree of freedom.

Varying~\eqref{eq:S1} with respect to $B_{\mu\nu}$ gives the algebraic equation of motion
\begin{equation}
  \gH^2B_{\mu\nu}+i\gH F_{\mu\nu}=0,\qquad B^{\rm cl}_{\mu\nu}=-\frac{i}{\gH}F_{\mu\nu}.
  \label{eq:Bcl}
\end{equation}
Substituting this solution into the first-order action reproduces the second-order action, $S^{(1)}_{\rm HLS}|_{B=B^{\rm cl}}=S^{(2)}_{\rm HLS}$. Equivalently, completing the square gives
\begin{equation}
  \Tr\Big[\frac{\gH^2}{2}B_{\mu\nu}B^{\mu\nu}+i\gH B^{\mu\nu}F_{\mu\nu}\Big]
  =\frac{\gH^2}{2}\Tr\Big[\big(B_{\mu\nu}+\tfrac{i}{\gH}F_{\mu\nu}\big)\big(B^{\mu\nu}+\tfrac{i}{\gH}F^{\mu\nu}\big)\Big]+\tfrac12\Tr\big(F_{\mu\nu}F^{\mu\nu}\big).
  \label{eq:square}
\end{equation}
Thus, eliminating the auxiliary tensor establishes the classical equivalence of the two formulations. The construction parallels the Palatini form of gravity, where the first-order Lagrangian is $\kappa^{-2}[\tfrac12G\,M(h)\,G-G\,\partial h]$ in terms of an independent connection $G$ and the metric density $h^{\mu\nu}$, and the field equation of $G$ is algebraic, $G=M^{-1}\partial h$~\cite{Brandt:2025eq}. Here $B_{\mu\nu}$ plays the role of $G$, the field strength $F_{\mu\nu}(\rho)$ that of $\partial h$, and the constant $\frac{\gH^2}{2}\one$ that of $M(h)$, up to the factor of $i$ of Euclidean signature. The decisive difference is that our kernel is a constant, whereas $M(h)$ depends on the metric.

At the quantum level the equivalence requires further checks: the Jacobian and contour of the shift of $B_{\mu\nu}$, a consistent treatment of the gauge-fixing and ghost sectors, and the regularization of the ultralocal Gaussian determinant, which is proportional to $\delta^D(0)$ and matters in the Wilsonian formulation of HLS where quadratic divergences are retained~\cite{Harada:2003jx,Harada:2000kb}.

Antisymmetric tensors also appear in chiral effective theories as propagating spin-one resonances~\cite{Ecker:1988te,Ecker:1989yg}, including first-order constructions with a Proca field~\cite{Kampf:2006yf}. In contrast, $B_{\mu\nu}$ in~\eqref{eq:S1} has no derivatives, its free two-point function is momentum independent (eq.~\eqref{eq:Bpropx} below), and it couples only to the field strength $F_{\mu\nu}(\rho)$. It therefore has no pole and no asymptotic state, and the physical vector field remains $\rho_\mu$. The construction must also be distinguished from BF theory, where the tensor has no quadratic term, integrating over it imposes $F_{\mu\nu}=0$, and the theory is topological~\cite{Horowitz:1989ng,Birmingham:1991ty}. In~\eqref{eq:S1} the quadratic term makes the integral Gaussian, and the topological case reappears only in the singular limit $\gH\to0$.

\section{The common quantum framework}
\label{sec:framework}

We now set up the quantum theory so that both formulations are treated on the same footing. We split every field into a background and a fluctuation. For the Goldstone fields, we use the target-space exponential map, which keeps the $G/H$ covariance manifest at every order~\cite{Honerkamp:1971xtx,AlvarezGaume:1981hn},
\begin{equation}
  \phi(x)={\rm Exp}_{\bar\phi(x)}\eta(x),\qquad \eta(x)\in T_{\bar\phi(x)}(G/H).
  \label{eq:geod}
\end{equation}
The Stueckelberg fluctuation is introduced multiplicatively on the unbroken factor of the representative,
\begin{equation}
  s(\sigma)=s(\bar\sigma)\exp\big(-i\chi^iT_i/f_\sigma\big),
  \label{eq:stuck}
\end{equation}
while the remaining fields are split linearly,
\begin{equation}
  \rho_\mu=\bar\rho_\mu+a_\mu,\qquad B_{\mu\nu}=\Bb_{\mu\nu}+b_{\mu\nu}.
  \label{eq:lin}
\end{equation}
With the choice~\eqref{eq:stuck}, the field $\chi$ transforms homogeneously in the adjoint representation of the background gauge group. We denote the physical backgrounds by $\bar\varphi=(\bar\phi,\bar\sigma,\bar\rho)$ and the bosonic fluctuations by $\Phi_{\rm bos}=(\eta,\chi,a_\mu,b_{\mu\nu})$. Writing $\Fb_{\mu\nu}=F_{\mu\nu}(\bar\rho)$ and $\Db_\mu Y=\partial_\mu Y-i\gH[\bar\rho_\mu,Y]$, the field strength~\eqref{eq:Fdef} expands as
\begin{equation}
  F_{\mu\nu}(\bar\rho+a)=\Fb_{\mu\nu}+K_{\mu\nu}[a]+G_{\mu\nu}[a],\qquad K_{\mu\nu}[a]=\Db_\mu a_\nu-\Db_\nu a_\mu,\qquad G_{\mu\nu}[a]=-i\gH[a_\mu,a_\nu].
  \label{eq:Fexp}
\end{equation}
Both $K_{\mu\nu}$ and $G_{\mu\nu}$ transform homogeneously under background gauge transformations, so the fluctuation expansion remains background covariant.

The HLS mass term $f_\sigma^2\Tr(\apar{}_\mu\apar{}^\mu)$ is a gauged Stueckelberg mass term~\cite{Ruegg:2003ps}. Expanding it around the background produces a bilinear mixing between the vector and Stueckelberg fluctuations,
\begin{equation}
  \cL_{\rm mix}=-m_A\,a^{i\mu}\,\Db_\mu\chi^i+\cdots.
  \label{eq:mix}
\end{equation}
Under an infinitesimal quantum gauge transformation with parameter $\omega^i$, the fluctuations transform as
\begin{equation}
  \delta_\omega a_\mu=\Db_\mu\omega-i\gH[a_\mu,\omega],\qquad \delta_\omega\chi^i=m_A\,\omega^i+O(\chi\omega).
  \label{eq:qgauge}
\end{equation}
The mixing~\eqref{eq:mix} must be removed to obtain diagonal vector and scalar propagators. We therefore fix both formulations with the same background-covariant $R_\zeta$ gauge condition and the same gauge parameter~\cite{Harada:2003jx,Tanabashi:1993sr,tHooft:1971qjg,Fujikawa:1972fe,Abbott:1980hw},
\begin{equation}
  \cF^i=\Db^\mu a^i_\mu-\zeta\,m_A\chi^i,\qquad
  \cL_{\rm gf}=\frac{1}{2\zeta}\cF^i\cF^i=\frac{1}{2\zeta}\big(\Db\cdot a\big)^2-m_A\chi^i\Db^\mu a^i_\mu+\frac{\zeta}{2}m_A^2\chi^i\chi^i.
  \label{eq:gf}
\end{equation}
After an integration by parts, the cross term in~\eqref{eq:gf} becomes $+m_Aa^{i\mu}\Db_\mu\chi^i$ and cancels the mixing~\eqref{eq:mix}. The Stueckelberg fluctuation is left with the gauge-dependent mass $\zeta m_A^2$. Thus, at $\zeta=1$ the vector block is minimal and of Laplace type, which is convenient for the heat-kernel expansion of section~\ref{sec:conseq}. The equivalence argument, however, does not require this gauge choice.

The Faddeev--Popov determinant is represented by adjoint ghosts $c$ and $\bar c$~\cite{Faddeev:1967fc}. Using~\eqref{eq:qgauge}, we obtain
\begin{equation}
  \Delta_{\rm gh}^{ij}=-\frac{\delta\cF^i}{\delta\omega^j}=\big(-\Db^\mu D_\mu+\zeta m_A^2\big)^{ij},\qquad S_{\rm gh}=\int\dd^Dx\,\bar c^{\,i}\Delta_{\rm gh}^{ij}c^j,
  \label{eq:FP}
\end{equation}
where $D_\mu$ is the full covariant derivative. At one loop it reduces to $\Delta_{\rm gh}=-\Db^2+\zeta m_A^2$. Each gauge-fixed effective action depends on $\zeta$ off shell, and our claim is that the two agree at the same $\zeta$.

Two properties of the auxiliary tensor make this framework useful. The first is that the gauge-fixing and ghost sectors are identical in the two formulations. The functional $\cF^i$ in~\eqref{eq:gf} is built only from $a_\mu$, $\chi$ and the background connection, so the Faddeev--Popov operator~\eqref{eq:FP} is independent of $B_{\mu\nu}$. Indeed, the auxiliary tensor transforms homogeneously, $\delta_\omega B_{\mu\nu}=-i\gH[B_{\mu\nu},\omega]$, so it introduces no new gauge transformation and does not modify the gauge orbits of $H_{\rm local}$.

\begin{figure}[!htbp]
\centering
\begin{tikzpicture}[x=1cm,y=1cm]
  \def\w{1.05}\def\hh{0.72}
  \foreach \lab [count=\c] in {\eta,\chi,a,b}{
     \node at ({(\c-0.5)*\w},0.35) {$\lab$};
     \node at (-0.35,{-(\c-0.5)*\hh}) {$\lab$};
  }
  \foreach \r/\c/\t in {1/1/\Delta_{\eta\eta},1/2/\Delta_{\eta\chi},1/3/\Delta_{\eta a},1/4/0,
                         2/1/\Delta_{\chi\eta},2/2/\Delta_{\chi\chi},2/3/\Delta_{\chi a},2/4/0,
                         3/1/\Delta_{a\eta},3/2/\Delta_{a\chi},3/3/\Delta^{\rm 1st}_{aa},3/4/M^{\T},
                         4/1/0,4/2/0,4/3/M,4/4/\Delta_{bb}}{
     \draw ({(\c-1)*\w+0.04},{-(\r-1)*\hh-0.04}) rectangle ({\c*\w-0.04},{-\r*\hh+0.04});
     \node at ({(\c-0.5)*\w},{-(\r-0.5)*\hh}) {\small $\t$};
  }
  \begin{scope}[xshift=6.3cm]
    \node at (1.6,0.25) {\small admissible couplings};
    \node[bgd,label=left:{$b$}] (b1) at (0,-0.75) {};
    \node[vtx] (v1) at (1.6,-0.75) {};
    \draw[aux] (b1) -- (v1);
    \draw[vec] (v1) -- (3.3,-0.75) node[right] {$a$};
    \node at (1.6,-1.15) {\small $\propto\gH K_{\mu\nu}[a]$};
    \node[bgd,label=left:{$b$}] (b2) at (0,-2.05) {};
    \coordinate (v2) at (1.6,-2.05);
    \draw[aux] (b2) -- (v2);
    \draw[sca] (v2) -- (3.3,-2.05) node[right] {$\eta,\chi$};
    \draw[line width=0.9pt] ($(v2)+(-0.13,-0.13)$) -- ($(v2)+(0.13,0.13)$);
    \draw[line width=0.9pt] ($(v2)+(-0.13,0.13)$) -- ($(v2)+(0.13,-0.13)$);
    \node at (1.6,-2.45) {\small forbidden};
  \end{scope}
\end{tikzpicture}
\caption{Block structure~\eqref{eq:noverlap} of the gauge-fixed bosonic fluctuation operator. The auxiliary row has only one non-zero off-diagonal entry, the mixing $M=\Delta_{ba}$ with the vector fluctuation. Its overlaps with the Goldstone, Stueckelberg and ghost sectors vanish identically, because $B_{\mu\nu}$ couples to $F_{\mu\nu}(\rho)$ and to nothing else. The right panel shows the one allowed $b$ vertex and the forbidden ones. Had $B_{\mu\nu}$ coupled to the Goldstones, integrating it out would have produced a nonlocal Goldstone kernel, and comparing the two formulations would have required control of the full coupled determinant. As it is, the auxiliary block has a single partner, and eliminating it amounts to one Schur complement in the vector channel.}
\label{fig:blocks}
\end{figure}
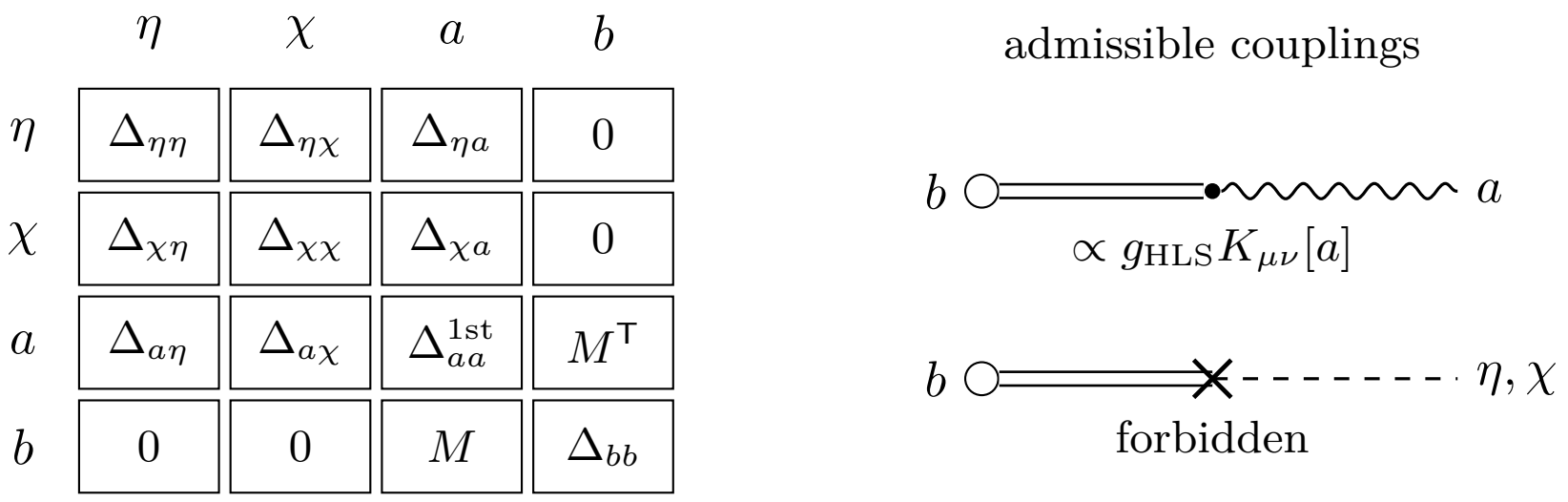

The second property is that $B_{\mu\nu}$ couples only to itself and to the hidden connection. The $B$-dependent part of~\eqref{eq:S1} is
\begin{equation}
  \cL_B=\Tr\Big[\frac{\gH^2}{2}B_{\mu\nu}B^{\mu\nu}+i\gH B^{\mu\nu}F_{\mu\nu}(\rho)\Big].
  \label{eq:LBtr}
\end{equation}
The first term contains only $B_{\mu\nu}$, and the second contains only $B_{\mu\nu}$ and $\rho_\mu$. Neither involves the Goldstone or Stueckelberg fields. Hence the mixed second variations between the auxiliary fluctuation and the Goldstone and Stueckelberg fluctuations vanish. Together with the $B$-independence of the gauge-fixing and ghost sectors, this gives
\begin{equation}
  \Delta_{b\eta}=\Delta_{b\chi}=\Delta_{bc}=\Delta_{b\bar c}=0
  \label{eq:noverlap}
\end{equation}
in the block decomposition of the gauge-fixed fluctuation operator with respect to $\Phi_{\rm bos}$ and the ghosts. The only non-zero off-diagonal block in the auxiliary row is therefore $\Delta_{ba}$, which describes the mixing of $b_{\mu\nu}$ with the vector fluctuation $a_\mu$ (figure~\ref{fig:blocks}).

\section{Equivalence of the gauge-fixed path integrals}
\label{sec:equivalence}

We establish the equivalence in two steps. In section~\ref{subsec:oneloop}, we verify it explicitly at one loop in a general background $R_\zeta$ gauge. In section~\ref{subsec:allorders}, we show that the same mechanism gives the equivalence to all orders in $\hbar$.

\subsection{One-loop verification}
\label{subsec:oneloop}

At one loop only the part of the action quadratic in the fluctuations matters. The Goldstone, Stueckelberg and ghost blocks do not involve $B_{\mu\nu}$, so the whole comparison takes place in the $(a,b)$ sector. Writing $X\cdot Y\equiv X^i_{\mu\nu}Y^{i\mu\nu}$ and using $\Tr(T_iT_j)=\frac12\delta_{ij}$, the $B$-dependent Lagrangian~\eqref{eq:LBtr} becomes
\begin{equation}
  \cL_B=\frac{\gH^2}{4}B\cdot B+\frac{i\gH}{2}B\cdot F.
  \label{eq:LB}
\end{equation}
Inserting $B=\Bb+b$ and $F=\Fb+K+G$ and sorting by the number of fluctuations, as done step by step in appendix~\ref{app:blocks}, the term linear in $b$ is $\frac12\,b\cdot(\gH^2\Bb+i\gH\Fb)$.
It vanishes when the auxiliary background is placed on its algebraic section,
\begin{equation}
  \Bb_{\mu\nu}=\Bb^{\rm cl}_{\mu\nu}\equiv-\frac{i}{\gH}\Fb_{\mu\nu}(\bar\rho).
  \label{eq:section}
\end{equation}
This condition is not an equation of motion for $\bar\rho$, $\bar\phi$ or $\bar\sigma$, which remain arbitrary. It is the HLS counterpart of the condition $\bar G=M^{-1}\partial\bar h$ of the Einstein--Hilbert theory~\cite{Brandt:2025eq}. It identifies the two background spaces through the classical relation~\eqref{eq:Bcl}, ensures the equality of the tree-level actions, since by~\eqref{eq:square} one has $S^{(1)}-S^{(2)}=\frac{\gH^2}{2}\int\dd^Dx\,\Tr[(\Bb-\Bb^{\rm cl})^2]$, and removes the $b$ tadpole. On the section, the remaining terms of~\eqref{eq:LBexp} reduce to
\begin{align}
  \text{order 0:}&\quad \tfrac14\Fb\cdot\Fb=\tfrac12\Tr\big(\Fb_{\mu\nu}\Fb^{\mu\nu}\big),\nonumber\\
  \text{order 1:}&\quad \frac{i\gH}{2}\Bb^{\rm cl}\cdot K=\tfrac12\Fb\cdot K,\qquad
  \text{order 2:}\quad \frac{i\gH}{2}\Bb^{\rm cl}\cdot G=\tfrac12\Fb\cdot G.
  \label{eq:onsection}
\end{align}

We order the bosonic fluctuations as $\Phi_{\rm bos}=(\eta,\chi,a_\mu,b_{\mu\nu})$. Using~\eqref{eq:noverlap}, the gauge-fixed bosonic Hessian of the first-order theory takes the block form shown in figure~\ref{fig:blocks},
\begin{equation}
  \Delta^{\rm 1st}_{\rm bos}=\begin{pmatrix}
    \Delta_{\eta\eta}&\Delta_{\eta\chi}&\Delta_{\eta a}&0\\
    \Delta_{\chi\eta}&\Delta_{\chi\chi}&\Delta_{\chi a}&0\\
    \Delta_{a\eta}&\Delta_{a\chi}&\Delta^{\rm 1st}_{aa}&M^{\T}\\
    0&0&M&\Delta_{bb}
  \end{pmatrix}.
  \label{eq:Hess}
\end{equation}
The auxiliary block is read off from $\frac{\gH^2}{4}b\cdot b=\frac12\,b\cdot\big(\frac{\gH^2}{2}b\big)$,
\begin{equation}
  \Delta_{bb}=\frac{\gH^2}{2}\delta^{ij}\one,\qquad \Delta_{bb}^{-1}=\frac{2}{\gH^2}\delta^{ij}\one,
  \label{eq:Dbb}
\end{equation}
where $\one$ is the identity on $\h$-valued two-forms. It is a constant multiple of the identity, it is invertible for $\gH^2>0$, and it depends neither on $\zeta$ nor on any background field. The mixing block follows from $\frac{i\gH}{2}b\cdot K$. Define the real first-order operator $(\K a)_{\mu\nu}=\Db_\mu a_\nu-\Db_\nu a_\mu$. Then $b\cdot\K a=2b^{\mu\nu}\Db_\mu a_\nu$, and integrating by parts gives its transpose with respect to the inner product $X\cdot Y$, $(\K^{\T}b)_\nu=-2\Db^\mu b_{\mu\nu}$. Since the cross term of a quadratic form $\frac12\Phi^{\T}\Delta\Phi$ is $b\cdot(Ma)$, we have
\begin{equation}
  M\equiv\Delta_{ba}=\frac{i\gH}{2}\K,\qquad M^{\T}=\Delta_{ab}=\frac{i\gH}{2}\K^{\T}.
  \label{eq:Mblock}
\end{equation}

The vector block of the first-order theory has three pieces, and none of them is a kinetic operator: the locking mass $m_A^2a_\nu$ from the Stueckelberg term, the gauge-fixing term $-\zeta^{-1}\Db_\nu\Db^\mu a_\mu$, and the cubic vertex $\frac12\Fb\cdot G$, which contributes one unit of $i\gH[\Fb_{\nu\mu},a^\mu]$ (appendix~\ref{app:blocks}). Collecting them,
\begin{equation}
  \big(\Delta^{\rm 1st}_{aa}a\big)_\nu=m_A^2\,a_\nu-\frac1\zeta\,\Db_\nu\Db^\mu a_\mu+i\gH\big[\Fb_{\nu\mu},a^\mu\big].
  \label{eq:D1aa}
\end{equation}
There is no $-\Db^2$ here at all, and only a single unit of the term $i\gH\,\ad\Fb$. The kinetic operator is generated by integrating out the auxiliary fluctuation.

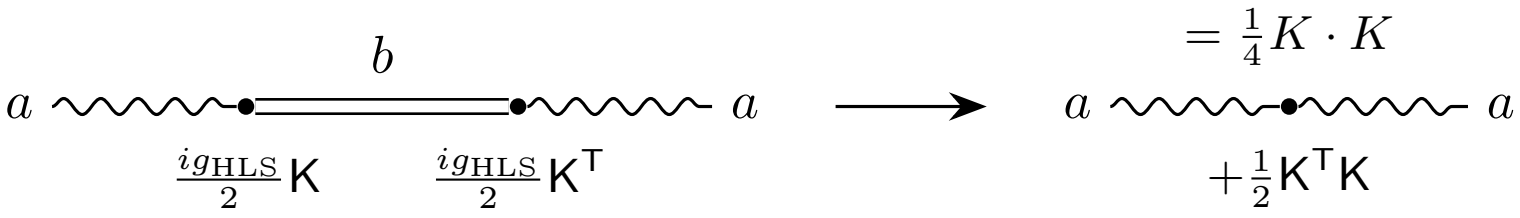
\begin{figure}[!htbp]
\centering
\begin{tikzpicture}
  \node (a1) at (0,0) {$a$};
  \node[vtx] (v1) at (1.5,0) {};
  \node[vtx] (v2) at (3.3,0) {};
  \node (a2) at (4.8,0) {$a$};
  \draw[vec] (a1) -- (v1);
  \draw[aux] (v1) -- (v2);
  \draw[vec] (v2) -- (a2);
  \node[above] at (2.4,0.1) {$b$};
  \node[below] at (1.5,-0.15) {\small $\frac{i\gH}{2}\K$};
  \node[below] at (3.3,-0.15) {\small $\frac{i\gH}{2}\K^{\T}$};
  \draw[-{Stealth[length=2.5mm]}, line width=0.6pt] (5.4,0) -- (6.4,0);
  \node (a3) at (7.0,0) {$a$};
  \node[vtx] (v3) at (8.4,0) {};
  \node (a4) at (9.8,0) {$a$};
  \draw[vec] (a3) -- (v3);
  \draw[vec] (v3) -- (a4);
  \node[above] at (8.4,0.15) {\small $=\tfrac14K\cdot K$};
  \node[below] at (8.4,-0.15) {\small $+\tfrac12\K^{\T}\K$};
\end{tikzpicture}
\caption{The Schur complement~\eqref{eq:schur} drawn as a diagram. Because the auxiliary line is ultralocal, the $a$--$b$--$a$ chain shrinks to a point and leaves a two-derivative operator acting on the vector fluctuation. This is how the whole vector kinetic term of the second-order theory, which is missing from the first-order action, gets generated. The factors of $i$ at the two vertices and the minus sign of the Schur complement together make the induced operator positive.}
\label{fig:schur}
\end{figure}

The auxiliary line is eliminated with the block determinant identity applied to~\eqref{eq:Hess},
\begin{equation}
  \Tr\ln\Delta^{\rm 1st}_{\rm bos}=\Tr\ln\Delta_{bb}+\Tr\ln\Big[\Delta^{\rm 1st}_{\rm rest}-\cM^{\T}\Delta_{bb}^{-1}\cM\Big],
  \label{eq:blockdet}
\end{equation}
where $\Delta^{\rm 1st}_{\rm rest}$ is the upper-left $3\times3$ block and $\cM=(0,0,M)$ is the bottom block row restricted to the first three columns. Because of~\eqref{eq:noverlap}, the Schur correction has only one non-zero entry, in the $aa$ block. Using~\eqref{eq:Mblock} and~\eqref{eq:Dbb}, we obtain
\begin{equation}
  -\cM^{\T}\Delta_{bb}^{-1}\cM=-\Big(\frac{i\gH}{2}\K^{\T}\Big)\Big(\frac{2}{\gH^2}\Big)\Big(\frac{i\gH}{2}\K\Big)=+\tfrac12\K^{\T}\K.
  \label{eq:schur}
\end{equation}
The two factors of $i$ in the mixing blocks combine with the minus sign of the Schur complement to give a positive operator. This is the role of the factor of $i$ in the $BF$ term of~\eqref{eq:S1}. Explicitly, from $(\K^{\T}\K a)_\nu=-2\Db^\mu(\Db_\mu a_\nu-\Db_\nu a_\mu)$ and the commutator $\Db^\mu\Db_\nu a_\mu=\Db_\nu\Db^\mu a_\mu+[\Db_\mu,\Db_\nu]a^\mu=\Db_\nu\Db^\mu a_\mu+i\gH[\Fb_{\nu\mu},a^\mu]$,
\begin{equation}
  \tfrac12\big(\K^{\T}\K a\big)_\nu=-\Db^2a_\nu+\Db_\nu\Db^\mu a_\mu+i\gH\big[\Fb_{\nu\mu},a^\mu\big].
  \label{eq:KKop}
\end{equation}
Thus $\frac12a\cdot(\frac12\K^{\T}\K a)=\frac14K\cdot K$, which is the part of the second-order gauge kinetic term that is quadratic in $a$. The ultralocal $b$ line has been contracted, as drawn in figure~\ref{fig:schur}. Adding~\eqref{eq:D1aa} and~\eqref{eq:KKop}, the $aa$ entry of the reduced operator is
\begin{equation}
  \big(\Delta^{\rm 2nd}_{aa}a\big)_\nu=\big(-\Db^2+m_A^2\big)a_\nu+\Big(1-\frac1\zeta\Big)\Db_\nu\Db^\mu a_\mu+2i\gH\big[\Fb_{\nu\mu},a^\mu\big].
  \label{eq:D2aa}
\end{equation}

Expanding the second-order kinetic term to quadratic order gives $\frac14K\cdot K+\frac12\Fb\cdot G$ (appendix~\ref{app:blocks}). The first term is~\eqref{eq:KKop}, and the second is one further unit of $i\gH[\Fb_{\nu\mu},a^\mu]$, so adding the same locking and gauge-fixing terms reproduces~\eqref{eq:D2aa}. The coefficient $2$ of the term linear in the background field strength thus arises in the first-order theory as $1+1$: one unit from the cubic vertex $\Bb^{\rm cl}\cdot G$ and one from the commutator in the Schur complement. Since no other block of~\eqref{eq:Hess} changes,
\begin{equation}
  \Delta^{\rm 1st}_{\rm rest}-\cM^{\T}\Delta_{bb}^{-1}\cM=\Delta^{\rm 2nd}_{\rm bos}\qquad\text{on the section~\eqref{eq:section}.}
  \label{eq:opid}
\end{equation}

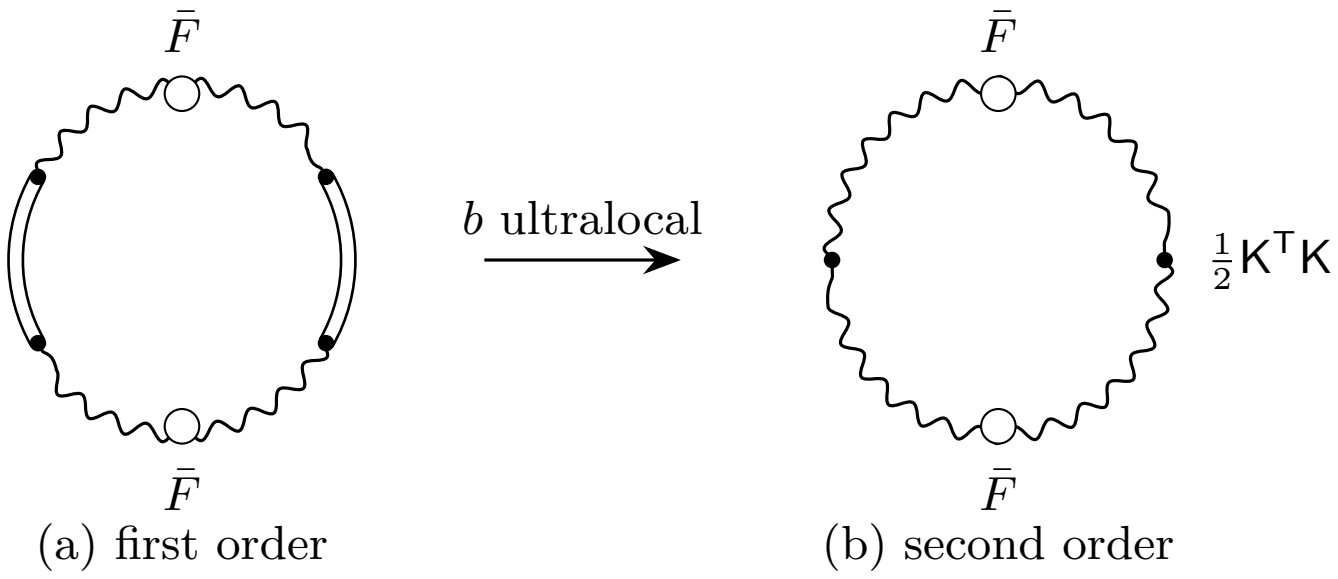
\begin{figure}[!htbp]
\centering
\begin{tikzpicture}
  \draw[vec] (150:1.1) arc (150:30:1.1);
  \draw[aux] (30:1.1) arc (30:-30:1.1);
  \draw[vec] (-30:1.1) arc (-30:-150:1.1);
  \draw[aux] (-150:1.1) arc (-150:-210:1.1);
  \foreach \an in {150,30,-30,-150}{\node[vtx] at (\an:1.1) {};}
  \node[bgd] at (90:1.1) {};  \node[above] at (90:1.25) {\small $\bar F$};
  \node[bgd] at (-90:1.1) {}; \node[below] at (-90:1.25) {\small $\bar F$};
  \node at (0,-1.9) {\small (a) first order};
  \draw[-{Stealth[length=2.5mm]}, line width=0.6pt] (2.0,0) -- (3.3,0);
  \node[above] at (2.65,0.05) {\small $b$ ultralocal};
  \begin{scope}[xshift=5.4cm]
    \draw[vec] (180:1.1) arc (180:0:1.1);
    \draw[vec] (0:1.1) arc (0:-180:1.1);
    \foreach \an in {0,180}{\node[vtx] at (\an:1.1) {};}
    \node[bgd] at (90:1.1) {};  \node[above] at (90:1.25) {\small $\bar F$};
    \node[bgd] at (-90:1.1) {}; \node[below] at (-90:1.25) {\small $\bar F$};
    \node[right] at (1.25,0) {\small $\tfrac12\K^{\T}\K$};
    \node at (0,-1.9) {\small (b) second order};
  \end{scope}
\end{tikzpicture}
\caption{A one-loop vacuum diagram with two insertions of the background field strength. (a) In the first-order theory the loop is made of $a$ lines (wavy) joined by $b$ lines (double) at the mixing vertices. (b) Because the $b$ propagator is ultralocal, each $b$ segment collapses to a contact vertex $\frac12\K^{\T}\K$, which is the second-order ring. The same contraction works for any number of insertions, so the two series of diagrams coincide term by term.}
\label{fig:rings}
\end{figure}

The same statement can be read diagrammatically with the Feynman rules of appendix~\ref{app:blocks} (figure~\ref{fig:rules}). A closed loop of $a$ lines with any number of background insertions contains $b$ lines only as segments between two mixing vertices. Since the $b$ propagator is proportional to $\delta^D(x-y)$, each segment collapses to a contact vertex, as shown in figure~\ref{fig:rings}. The first-order ring is thus equal, diagram by diagram, to the second-order ring with the contact vertex $\frac12\K^{\T}\K$.

We therefore find that, for arbitrary backgrounds $(\bar\phi,\bar\sigma,\bar\rho)$, with the auxiliary background on the section~\eqref{eq:section} and both formulations fixed in the background $R_\zeta$ gauge~\eqref{eq:gf} with the same $\zeta$, the one-loop effective actions agree off shell in every dimension $D$,
\begin{equation}
  \Gfirst[\bar\varphi;\zeta]=\tfrac12\Tr\ln\Delta^{\rm 1st}_{\rm bos}-\Tr\ln\Delta_{\rm gh}=\tfrac12\Tr\ln\Delta^{\rm 2nd}_{\rm bos}-\Tr\ln\Delta_{\rm gh}=\Gsecond[\bar\varphi;\zeta],
  \label{eq:main}
\end{equation}
up to the constant in~\eqref{eq:trlnbb} below. The ghost terms agree because the ghost sector does not involve $B_{\mu\nu}$. For the bosonic part, the decomposition~\eqref{eq:blockdet} is legitimate because $\Delta_{bb}$ is invertible. Its first term is a constant, and by~\eqref{eq:opid} its second term is $\Tr\ln\Delta^{\rm 2nd}_{\rm bos}$. The constant is
\begin{equation}
  \tfrac12\Tr\ln\Delta_{bb}=\frac{n_B}{2}\ln\Big(\frac{\gH^2}{2}\Big)\int\dd^Dx\,\delta^D(0)\;\overset{\text{dim.\ reg.}}{=}\;0,\qquad n_B\equiv N_\h\frac{D(D-1)}{2},
  \label{eq:trlnbb}
\end{equation}
where $n_B$ is the dimension of the fibre of $\h$-valued two-forms. The last equality uses $\delta^D(0)=\int\dd^Dk/(2\pi)^D=0$ in dimensional regularization. This is the only place in the calculation that depends on the regulator. For any regulator, the contribution is independent of the background fields, so it cannot renormalize couplings or modify counterterms, and it is a pure volume term that cancels in normalized correlation functions.

The argument never used the background equations of motion, never fixed $\zeta$ and never fixed $D$.

\subsection{The all-orders argument}
\label{subsec:allorders}

The one-loop calculation suggests that the equivalence does not depend on the loop expansion. Its ingredients are the properties established in section~\ref{sec:framework}: the Gaussian of $B_{\mu\nu}$ has an ultralocal and field-independent covariance, $B_{\mu\nu}$ couples only to the hidden connection, and the gauge and ghost sectors are untouched. We now show that these properties suffice to prove the equivalence to all orders in $\hbar$.

We write the quadratic form of~\eqref{eq:LB} explicitly as $\frac{\gH^2}{4}B\cdot B=\frac12B^i_{\mu\nu}C^{ij,\mu\nu\rho\sigma}B^j_{\rho\sigma}$, with
\begin{equation}
  C^{ij,\mu\nu\rho\sigma}=\frac{\gH^2}{2}\,\delta^{ij}\one^{\mu\nu\rho\sigma}\delta^D(x-y),\qquad
  \one^{\mu\nu\rho\sigma}=\tfrac12\big(\delta^{\mu\rho}\delta^{\nu\sigma}-\delta^{\mu\sigma}\delta^{\nu\rho}\big).
  \label{eq:cov}
\end{equation}
Here $\one^{\mu\nu\rho\sigma}$ is the identity on the bundle $\Lambda^2\otimes\h$ of $\h$-valued two-forms. The covariance $C$ has three important properties: it is \emph{ultralocal}, since it contains no derivatives; it is \emph{field-independent}, since it depends only on the constant $\gH^2$; and it is positive definite for real $\gH^2>0$. The position-space propagator is
\begin{equation}
  \big\langle B^i_{\mu\nu}(x)B^j_{\rho\sigma}(y)\big\rangle_0=\frac{2}{\gH^2}\,\delta^{ij}\one_{\mu\nu\rho\sigma}\,\delta^D(x-y),
  \label{eq:Bpropx}
\end{equation}
which is momentum independent and has no pole. Since $C$ is field-independent, the natural ultralocal metric on $\h$-valued two-forms, $\langle\delta B,\delta B\rangle=\int\dd^Dx\,\Tr(\delta B_{\mu\nu}\delta B^{\mu\nu})$, is flat, and it induces a flat, translation-invariant measure $\cD B$.

The integral over $B$ factorizes into independent one-dimensional Gaussians, one for every spacetime point and every fibre direction, which are evaluated in appendix~\ref{app:gauss} (figure~\ref{fig:fibre}). The source term is imaginary, but the integral converges on the real contour, and
\begin{equation}
  \cI[\rho]\equiv\int\cD B\,e^{-\int\dd^Dx\,\cL_B}=\cN\exp\Big\{-\tfrac12\int\dd^Dx\,\Tr\big(F_{\mu\nu}F^{\mu\nu}\big)\Big\},
  \label{eq:Ires}
\end{equation}
where $\cN=[\det C]^{-1/2}$ is independent of all fields. The induced term is precisely the gauge kinetic term in~\eqref{eq:S2}, and the factor of $i$ in the $BF$ term is what makes the induced weight damping. Equivalently, one may shift $B_{\mu\nu}\to B'_{\mu\nu}-\frac{i}{\gH}F_{\mu\nu}$. The shift does not depend on $B$, so its Jacobian is unity and no anomalous Jacobian arises.

Let $J$ denote sources for the physical fields $\varphi=(\pi,\sigma,\rho)$ only. Since $B_{\mu\nu}$ is auxiliary, no independent source is coupled to it. The two gauge-fixed generating functionals are
\begin{align}
  Z_{\rm 1st}[J;\zeta]&=\int\cD\mu[\pi,\sigma]\,\cD\rho\,\cD B\,\cD c\,\cD\bar c\;e^{-S^{(1)}_{\rm HLS}-S_{\rm gf}-S_{\rm gh}+\int J\cdot\varphi},\label{eq:Z1}\\
  Z_{\rm 2nd}[J;\zeta]&=\int\cD\mu[\pi,\sigma]\,\cD\rho\,\cD c\,\cD\bar c\;e^{-S^{(2)}_{\rm HLS}-S_{\rm gf}-S_{\rm gh}+\int J\cdot\varphi}.\label{eq:Z2}
\end{align}
Here $\cD\mu[\pi,\sigma]$ is the $G$-invariant measure on the enlarged coset, and the gauge-fixing and ghost actions are those of~\eqref{eq:gf} and~\eqref{eq:FP}.

Our main result is the following. Assume that (i) $\cD B$ is the translation-invariant flat measure induced by the ultralocal metric; (ii) $\gH^2$ is real and positive; and (iii) the regulator preserves the translation invariance of $\cD B$ and introduces no $B$-dependent weight. Then, for every spacetime dimension $D$, every common gauge parameter $\zeta>0$ and every source $J$,
\begin{equation}
  Z_{\rm 1st}[J;\zeta]=\cN\,Z_{\rm 2nd}[J;\zeta],
  \label{eq:ZZ}
\end{equation}
where $\cN$ is independent of the fields, of $J$ and of $\zeta$. Consequently, all normalized correlation functions of the physical fields coincide. With $W=-\ln Z$ and $\Gamma$ its Legendre transform,
\begin{equation}
  W_{\rm 1st}[J;\zeta]=W_{\rm 2nd}[J;\zeta]-\ln\cN,\qquad \Gamma_{\rm 1st}[\varphi;\zeta]=\Gamma_{\rm 2nd}[\varphi;\zeta]-\ln\cN,
  \label{eq:WW}
\end{equation}
to all orders in $\hbar$.

To prove the statement, we first note that the gauge-fixing and ghost sectors do not involve $B_{\mu\nu}$. By~\eqref{eq:noverlap}, the Goldstone--Stueckelberg sector and the source term are also independent of the auxiliary tensor. We may therefore perform the $B$ integration first, at fixed $(\pi,\sigma,\rho,c,\bar c)$ and fixed $J$, which is the integral $\cI[\rho]$ of~\eqref{eq:Ires}. Substituting~\eqref{eq:Ires} into~\eqref{eq:Z1} and comparing with~\eqref{eq:Z2} gives~\eqref{eq:ZZ}, and~\eqref{eq:WW} follows because rescaling $Z$ by a constant shifts $W$ and $\Gamma$ by a constant. The constant is $-\ln\cN=\frac12\Tr\ln C$, which coincides with the one-loop constant~\eqref{eq:trlnbb}. In dimensional regularization $\delta^D(0)=0$, so $\cN=1$~\cite{tHooft:1972tcz}. With a cutoff or on a lattice it is generally non-zero, but it remains independent of all fields and cancels in normalized correlation functions.

It is useful to clarify the role of the assumptions. Assumption (i) concerns the measure: a $B$-dependent weight, or a background-dependent $\gH$, would make the normalization field dependent. Assumption (ii) excludes $\gH^2=0$, where the first-order theory becomes the topological BF system, and assumption (iii) is discussed in section~\ref{sec:conseq}. The result also relies on $B_{\mu\nu}$ having no kinetic term, unlike in Kalb--Ramond~\cite{Kalb:1974yc} or Freedman--Townsend~\cite{Freedman:1980us} systems, where $\Delta_{bb}$ would be a differential operator.

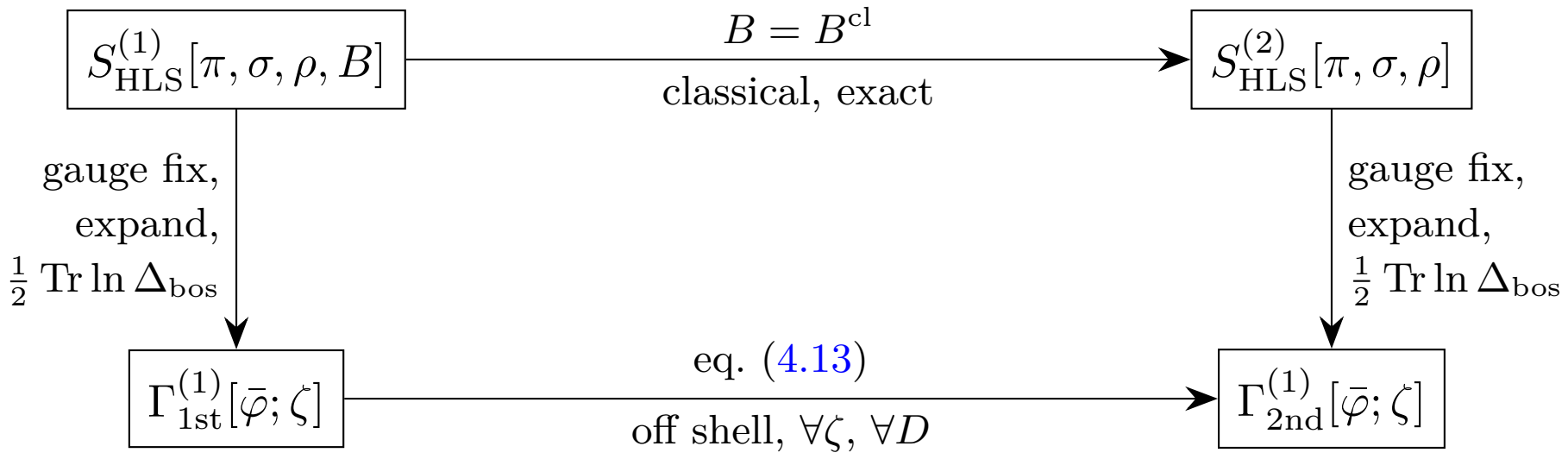
\begin{figure}[!htbp]
\centering
\begin{tikzpicture}[box/.style={draw, inner sep=4pt}]
  \node[box] (S1) at (0,2.6) {$S^{(1)}_{\rm HLS}[\pi,\sigma,\rho,B]$};
  \node[box] (S2) at (8.4,2.6) {$S^{(2)}_{\rm HLS}[\pi,\sigma,\rho]$};
  \node[box] (G1) at (0,0) {$\Gfirst[\bar\varphi;\zeta]$};
  \node[box] (G2) at (8.4,0) {$\Gsecond[\bar\varphi;\zeta]$};
  \draw[-{Stealth[length=2.5mm]}] (S1) -- node[above] {\small $B=B^{\rm cl}$} node[below] {\small classical, exact} (S2);
  \draw[-{Stealth[length=2.5mm]}] (S1) -- node[left, align=right] {\small gauge fix,\\ \small expand,\\ \small $\tfrac12\Tr\ln\Delta_{\rm bos}$} (G1);
  \draw[-{Stealth[length=2.5mm]}] (S2) -- node[right, align=left] {\small gauge fix,\\ \small expand,\\ \small $\tfrac12\Tr\ln\Delta_{\rm bos}$} (G2);
  \draw[-{Stealth[length=2.5mm]}] (G1) -- node[above] {\small eq.~\eqref{eq:main}} node[below] {\small off shell, $\forall\zeta$, $\forall D$} (G2);
\end{tikzpicture}
\caption{Logical structure of the result. The upper arrow is the classical auxiliary-field identity~\eqref{eq:Bcl} and the lower arrow is eq.~\eqref{eq:main}, so quantizing and eliminating the auxiliary \emph{tensor} commute. We do not know whether the corresponding diagram for eliminating the hidden \emph{connection} commutes; see section~\ref{sec:concl}.}
\label{fig:square}
\end{figure}

Finally, restricting the auxiliary background to the section~\eqref{eq:section} in section~\ref{subsec:oneloop} is not a loss of generality, since $S^{(1)}-S^{(2)}$ is quadratic in $\Bb-\Bb^{\rm cl}$ and no source couples to $B_{\mu\nu}$. Hence $\Gsecond[\bar\varphi]=\Gfirst[\bar\varphi,\Bb^{\rm cl}]$, which is~\eqref{eq:main}. Figure~\ref{fig:square} summarizes the logic.

\section{Renormalization and scheme dependence}
\label{sec:conseq}

Equation~\eqref{eq:opid} identifies the operators and not only their determinants, so the two formulations share their entire proper-time expansions. For a Laplace-type operator $\Delta=-(\Db^2+E)$ on a vector bundle over flat space with curvature $\Omega_{\mu\nu}=[\Db_\mu,\Db_\nu]$, the heat trace is~\cite{Vassilevich:2003xt}
\begin{align}
  \Tr e^{-s\Delta}&=\frac{1}{(4\pi s)^{D/2}}\int\dd^Dx\,\tr\big(a_0+s\,a_1+s^2a_2+\cdots\big),\nonumber\\
  a_0&=\one,\qquad a_1=E,\qquad a_2=\tfrac12E^2+\tfrac1{12}\Omega_{\mu\nu}\Omega^{\mu\nu}+\tfrac16\Db^2E.
  \label{eq:heat}
\end{align}
Identical operators have identical coefficients, so $a_n[\Delta^{\rm 1st}_{\rm rest}-\cM^{\T}\Delta_{bb}^{-1}\cM]=a_n[\Delta^{\rm 2nd}_{\rm bos}]$ for all $n$. The expansion is applied to the Schur-reduced operator, since $\Delta^{\rm 1st}_{\rm bos}$ itself is not of Laplace type. In $D=2n-\epsilon$ the logarithmically divergent part of $\frac12\Tr\ln\Delta$ is $-\frac1\epsilon(4\pi)^{-n}\int\dd^Dx\,\tr a_n$. Consequently, every one-loop counterterm of the two formulations agrees in every dimension: those in $D=2-\epsilon$ are governed by $a_1$ and those in $D=4-\epsilon$ by $a_2$.

As an illustration, at $\zeta=1$ the $\Fb^2$ pole in $D=4-\epsilon$ is $-\frac1\epsilon\frac{1}{16\pi^2}\frac74\gH^2C_A\int\dd^Dx\,\Fb\cdot\Fb$, with $C_A$ the adjoint Casimir (appendix~\ref{app:heat}). Without the Stueckelberg scalar the coefficient $\frac74$ becomes $\frac{11}{6}$, the familiar $\frac{11}{3}C_A$ of the Yang--Mills beta function.

The first-order theory has three dimension-four operators in the gauge sector, $\Tr(B_{\mu\nu}B^{\mu\nu})$, $\Tr(B^{\mu\nu}F_{\mu\nu})$ and $\Tr(F_{\mu\nu}F^{\mu\nu})$. They are not independent. We write the renormalized gauge sector as
\begin{equation}
  \cL_{\rm gauge}=\Tr\Big[\frac\kappa2B_{\mu\nu}B^{\mu\nu}+i\lambda\,B^{\mu\nu}F_{\mu\nu}+\frac\tau2F_{\mu\nu}F^{\mu\nu}\Big],\qquad
  \cL_{\rm gauge}\longrightarrow\frac12\Big(\frac{\lambda^2}{\kappa}+\tau\Big)\Tr\big(F_{\mu\nu}F^{\mu\nu}\big),
  \label{eq:Lgauge}
\end{equation}
with $\kappa=\gH^2+\delta\kappa$, $\lambda=\gH+\delta\lambda$ and $\tau=\delta\tau$, since the tree-level first-order action has no $F^2$ term. The second form follows from eliminating $B_{\mu\nu}$ through $\kappa B_{\mu\nu}+i\lambda F_{\mu\nu}=0$. Only the combination $\lambda^2/\kappa+\tau$ is physical. Indeed, the rescaling $B_{\mu\nu}\to zB_{\mu\nu}$, which sends $(\kappa,\lambda,\tau)\to(z^2\kappa,z\lambda,\tau)$, and the shift $B_{\mu\nu}\to B_{\mu\nu}-icF_{\mu\nu}$, which sends $(\kappa,\lambda,\tau)\to(\kappa,\lambda-c\kappa,\tau-\kappa c^2+2\lambda c)$, both have a field-independent Jacobian and both leave $\lambda^2/\kappa+\tau$ unchanged. The three operators therefore span a one-dimensional space of physical renormalizations, namely the renormalization of $\gH$, whose one-loop running is computed in the second-order formulation~\cite{Harada:2003jx,Harada:1992np,Tanabashi:1993sr} and by~\eqref{eq:main} carries over unchanged to the first-order variables.

The regulator enters the comparison in exactly one place, eq.~\eqref{eq:trlnbb}, which matters in HLS because its Wilsonian treatment keeps quadratic divergences~\cite{Harada:2003jx,Harada:2000kb}. In dimensional regularization $\delta^D(0)=0$ and the two effective actions are equal. With a momentum cutoff or on a lattice, $\delta^D(0)$ is a non-zero constant, so $\cN$ is a non-zero constant that contributes to no beta function. The one real restriction is the ultralocality of~\eqref{eq:Bpropx}: a regulator that smears the $B_{\mu\nu}$ propagator over a finite region would invalidate the identity at finite cutoff, and the equivalence would then have to be recovered in the continuum limit.

\section{Conclusion and outlook}
\label{sec:concl}
To summarize, the first-order and second-order formulations of hidden local symmetry define the same quantum theory. At one loop the auxiliary block is the constant, ultralocal $\Delta_{bb}$, it mixes only with the vector fluctuation, and its Schur complement rebuilds the second-order vector operator, including the coefficient $2$ of $i\gH\ad\Fb$. Under the three conditions of section~\ref{subsec:allorders}, the gauge-fixed generating functionals agree up to a field-independent constant, for every $D$, every $\zeta$ and every source. As a result, all heat-kernel coefficients, counterterms and one-loop beta functions coincide, and $\Tr(B^2)$, $\Tr(BF)$ and $\Tr(F^2)$ carry the single renormalization of $\gH$.

The result concerns the elimination of the auxiliary tensor, whose field equation~\eqref{eq:Bcl} is algebraic and exact. It says nothing about the elimination of the hidden connection, which has only an asymptotic solution in powers of $p^2/m_A^2$~\cite{Harada:2003jx}, and for which it is not known whether quantization and elimination commute~\cite{Appelquist:1974tg}. Our analysis is also restricted to flat $\mathbb R^D$ and a trivial $H$-bundle.

Within these limits, the result allows the threshold matching of HLS onto the Goldstone theory~\cite{Harada:2003jx,Tanabashi:1993sr,Appelquist:1974tg} to be done in whichever variables are more convenient. The first-order variables are a natural choice, since the auxiliary block is trivial to invert and the vector kinetic operator appears as a Schur complement. We plan to present the complete one-loop determinant of first-order HLS in $D=2-\epsilon$, and the extension to curved backgrounds, in future work.

\section*{Acknowledgments}

This work grew out of the M.S.\ thesis of H.M.N.\ at the Department of Theoretical Physics, University of Dhaka. H.M.N.\ is deeply grateful to Prof.~M.~Arshad Momen, co-supervisor of the thesis and his teacher in quantum field theory, who showed him how to approach the main problem of the thesis and how to present its solution in this paper. He is equally grateful to Dr.~Md Tanjib Atique Khan, supervisor of the thesis, for his guidance throughout the thesis and in planning and carrying out this work. We thank the Department of Theoretical Physics, University of Dhaka, for its hospitality and support throughout this project. The authors take sole responsibility for the material presented.

\appendix
\section{Conventions}
\label{app:conv}

We work in Euclidean signature throughout, with $\delta_{\mu\nu}={\rm diag}(+,\dots,+)$, and repeated indices are summed. The generators of $\h$ are Hermitian, with $[T_i,T_j]=if_{ij}{}^kT_k$ and $\Tr(T_iT_j)=\frac12\delta_{ij}$. For the coset directions $X_a$, $\Tr(X_aX_b)=\frac12\delta_{ab}$ and $\Tr(T_iX_a)=0$. A reductive coset $\g=\h\oplus\kk$ has $[\h,\kk]\subseteq\kk$, and a symmetric coset satisfies in addition $[\kk,\kk]\subseteq\h$. For $\h$-valued antisymmetric tensors we use the shorthand
\begin{equation}
  X\cdot Y\equiv X^i_{\mu\nu}Y^{i\mu\nu},\qquad \Tr\big(X_{\mu\nu}Y^{\mu\nu}\big)=\tfrac12X\cdot Y.
  \label{eq:dotprod}
\end{equation}
The identity on $\Lambda^2\otimes\h$ is $\one^{\mu\nu\rho\sigma}=\frac12(\delta^{\mu\rho}\delta^{\nu\sigma}-\delta^{\mu\sigma}\delta^{\nu\rho})$. It satisfies $\one^{\mu\nu\rho\sigma}X_{\rho\sigma}=X^{\mu\nu}$ for antisymmetric $X$, and $\one^{\mu\nu}{}_{\mu\nu}=D(D-1)/2$. The adjoint action is $\ad(Y)Z\equiv[Y,Z]$, and with the conventions~\eqref{eq:Fdef} one has $[\Db_\mu,\Db_\nu]Y=-i\gH[\Fb_{\mu\nu},Y]$. Fluctuation operators are specified by their action on the fluctuation, normalized so that the quadratic action of an $\h$-valued field $\Phi$ reads $\int\dd^Dx\,\Tr\big(\Phi\,\Delta\Phi\big)=\frac12\int\dd^Dx\,\Phi^i(\Delta\Phi)^i$. In the diagrams, a double line denotes the auxiliary fluctuation $b_{\mu\nu}$, a wavy line the vector fluctuation $a_\mu$, a dashed line a scalar fluctuation, a solid line with an arrow a ghost, a filled dot a vertex, and an open circle an insertion of the background field strength $\Fb_{\mu\nu}$.

\section{The Gaussian integral over \texorpdfstring{$\Lambda^2\otimes\h$}{Lambda2 x h}}
\label{app:gauss}

\begin{figure}[!htbp]
\centering
\begin{tikzpicture}
  \node[left] at (0,0) {$x$};
  \draw[aux] (0,0) -- (3.4,0);
  \node[vtx] at (1.7,0) {};
  \node[right] at (3.4,0) {$y$};
  \node[above] at (1.7,0.15) {\small $\langle BB\rangle_0\propto\delta^D(x-y)$};
  \node[below] at (1.7,-0.25) {\small ultralocal: no line of finite extent};
  \begin{scope}[xshift=7.6cm]
    \node at (1.1,0.85) {\small $n_B$ independent fibre modes};
    \foreach \yy in {0.35,-0.05,-0.45}{\draw[aux] (0,\yy) -- (2.2,\yy);}
    \node at (1.1,-0.95) {\small each an exact Gaussian~\eqref{eq:B2}};
  \end{scope}
\end{tikzpicture}
\caption{Why the auxiliary integral can be done exactly. The covariance~\eqref{eq:cov} is ultralocal and proportional to the identity on $\Lambda^2\otimes\h$, so the functional integral factorizes over spacetime points and over the $n_B$ fibre directions. Each factor is the elementary Gaussian~\eqref{eq:B2}. For a propagating auxiliary field the covariance would be a differential operator and this factorization would fail.}
\label{fig:fibre}
\end{figure}
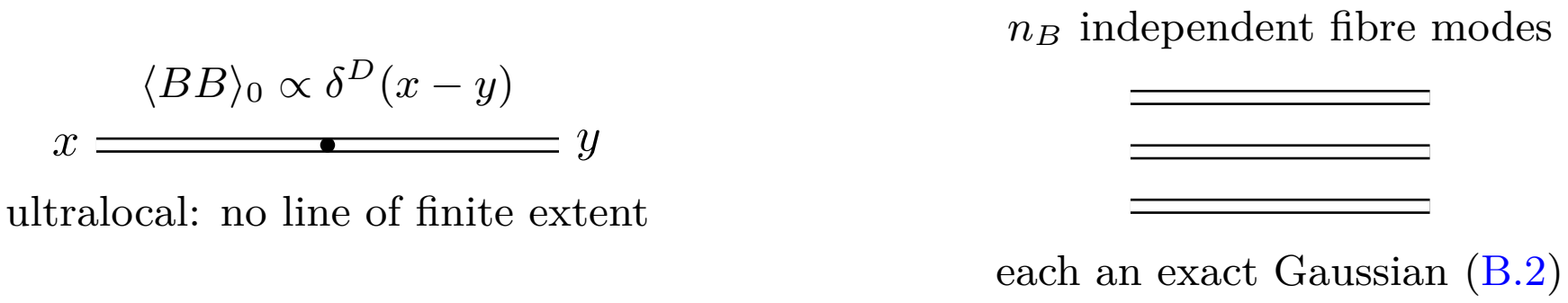

Here we evaluate the integral of section~\ref{subsec:allorders} fibre by fibre, without any change of variables. Choose a basis $\{e_A\}$, $A=1,\dots,n_B$, of $\Lambda^2\otimes\h$ that is orthonormal with respect to the product $X\cdot Y$ of~\eqref{eq:dotprod}, and write $B=\sum_A\beta_Ae_A$ and $F=\sum_A\varphi_Ae_A$, with $\beta_A$ and $\varphi_A$ real functions of $x$. Using~\eqref{eq:dotprod},
\begin{equation}
  \int\dd^Dx\,\Tr\Big[\frac{\gH^2}{2}B_{\mu\nu}B^{\mu\nu}+i\gH B^{\mu\nu}F_{\mu\nu}\Big]=\int\dd^Dx\sum_A\Big[\frac{\gH^2}{4}\beta_A^2+\frac{i\gH}{2}\beta_A\varphi_A\Big].
  \label{eq:B1}
\end{equation}
In this basis the covariance~\eqref{eq:cov} is $\gH^2/2$ times the identity, so the integral is a product of independent one-dimensional integrals. Each is a Fourier transform of a Gaussian,
\begin{equation}
  \int_{-\infty}^{\infty}\frac{\dd\beta}{\sqrt{2\pi}}\;e^{-\alpha\beta^2-i\kappa\beta}=\frac{1}{\sqrt{2\alpha}}\,e^{-\kappa^2/4\alpha},\qquad {\rm Re}\,\alpha>0,\quad\kappa\in\mathbb R.
  \label{eq:B2}
\end{equation}
This follows by completing the square, $\alpha\beta^2+i\kappa\beta=\alpha(\beta+i\kappa/2\alpha)^2+\kappa^2/4\alpha$, and shifting the contour by the imaginary amount $-i\kappa/2\alpha$, which is allowed because the integrand is entire and Gaussian damped. For real $B^i_{\mu\nu}$ and $F^i_{\mu\nu}$ the modulus of the integrand is $\exp(-\frac{\gH^2}{4}B\cdot B)$ and the linear term contributes only a phase, so the integral converges on the real contour. With $\alpha=\gH^2/4$ and $\kappa=\gH\varphi_A/2$, each mode gives the factor $(\gH^2/2)^{-1/2}\exp(-\varphi_A^2/4)$.
Putting the modes back together and using $\sum_A\varphi_A^2=F\cdot F=2\Tr(F_{\mu\nu}F^{\mu\nu})$,
\begin{equation}
  \int\cD B\;e^{-\int\Tr[\frac{\gH^2}{2}B^2+i\gH BF]}=\cN\exp\Big[-\tfrac12\int\dd^Dx\,\Tr\big(F_{\mu\nu}F^{\mu\nu}\big)\Big],\qquad \cN=\prod_{x,A}\Big(\frac{\gH^2}{2}\Big)^{-1/2},
  \label{eq:B4}
\end{equation}
which is eq.~\eqref{eq:Ires}, with $-\ln\cN$ equal to~\eqref{eq:trlnbb}. Figure~\ref{fig:fibre} illustrates the factorization, which is exactly the property that a Kalb--Ramond or Freedman--Townsend auxiliary lacks: there the covariance is a differential operator and the factorization fibre by fibre is lost.

\section{Explicit block operators and Feynman rules}
\label{app:blocks}

Only the $b$ row and column and the $aa$ entry of~\eqref{eq:Hess} differ between the two formulations. The $\eta\eta$, $\eta\chi$, $\chi\chi$, $\eta a$ and $\chi a$ blocks are identical and are not reproduced.

\subsection{Expansion of the auxiliary Lagrangian}

Inserting the splitting~\eqref{eq:lin} and the expansion~\eqref{eq:Fexp} into~\eqref{eq:LB} and organizing by the number of fluctuations, with $K$ linear and $G$ quadratic in $a$, we obtain
\begin{align}
  \cL_B=\;&\underbrace{\frac{\gH^2}{4}\Bb\cdot\Bb+\frac{i\gH}{2}\Bb\cdot\Fb}_{\text{order }0}
  \;+\;\underbrace{\tfrac12\,b\cdot\big(\gH^2\Bb+i\gH\Fb\big)+\frac{i\gH}{2}\Bb\cdot K}_{\text{order }1}\nonumber\\
  &+\underbrace{\frac{\gH^2}{4}b\cdot b+\frac{i\gH}{2}b\cdot K+\frac{i\gH}{2}\Bb\cdot G}_{\text{order }2}
  \;+\;\underbrace{\frac{i\gH}{2}b\cdot G}_{\text{order }3}.
  \label{eq:LBexp}
\end{align}
On the section~\eqref{eq:section}, the order-zero term is the tree-level second-order Lagrangian $\frac12\Tr(\Fb^2)$, and the order-one term is its linear term, $\frac{\delta}{\delta a_\mu}[\frac14F\cdot F]_{a=0}a_\mu$, which the background field method removes in the usual way.

\subsection{The vector block}

The vector block of the first-order theory has three pieces. The first is the locking mass: since $\apar{}_\mu$ is linear in $A_\mu=\gH\rho_\mu$, the term $f_\sigma^2\Tr(\apar{}_\mu\apar{}^\mu)$ contains $f_\sigma^2\gH^2\Tr(a_\mu a^\mu)=\frac12m_A^2\,a^{i\mu}a^i_\mu$, which contributes $m_A^2a_\nu$. The second is the gauge-fixing term~\eqref{eq:gf}, which after an integration by parts reads $\frac{1}{2\zeta}(\Db\cdot a)^2=\frac12a^{i\nu}\big(-\zeta^{-1}\Db_\nu\Db^\mu a_\mu\big)^i$. The third is the cubic vertex $\frac{i\gH}{2}\Bb^{\rm cl}\cdot G=\frac12\Fb\cdot G$ of~\eqref{eq:onsection}. In components $G^i_{\mu\nu}=\gH f^{ijk}a^j_\mu a^k_\nu$, since $-i\gH[a_\mu,a_\nu]=-i\gH\,a^j_\mu a^k_\nu\,if_{jk}{}^iT_i$, so
\begin{equation}
  \tfrac12\Fb\cdot G=\tfrac12\gH f^{ijk}\Fb^i_{\mu\nu}a^{j\mu}a^{k\nu}=\tfrac12\,a^{i\nu}\big(i\gH[\Fb_{\nu\mu},a^\mu]\big)^i,
  \label{eq:FGcomp}
\end{equation}
where the last step uses $(i\gH[\Fb_{\nu\mu},a^\mu])^j=\gH f^{ijk}\Fb^i_{\nu\mu}a^{k\mu}$. 
These three pieces add up to~\eqref{eq:D1aa}. For comparison, the second-order kinetic term expands to quadratic order, with~\eqref{eq:Fexp}, as
\begin{equation}
  \tfrac14F\cdot F\Big|_{\text{order 2}}=\tfrac14\Big[K\cdot K+2\,\Fb\cdot G\Big].
  \label{eq:FF2}
\end{equation}
The first term gives~\eqref{eq:KKop}, and by~\eqref{eq:FGcomp} the second gives one further unit of $i\gH[\Fb_{\nu\mu},a^\mu]$.

\subsection{Feynman rules and diagrammatics}

\begin{figure}[!htbp]
\centering
\begin{tikzpicture}
  \foreach \k in {0,2,4}{
    \draw[vec] ({60*\k}:1.2) arc ({60*\k}:{60*\k+60}:1.2);
    \node[bgd] at ({60*\k+30}:1.2) {};
    \node at ({60*\k+30}:1.6) {\small $\bar F$};
  }
  \foreach \k in {1,3,5}{\draw[aux] ({60*\k}:1.2) arc ({60*\k}:{60*\k+60}:1.2);}
  \foreach \k in {0,...,5}{\node[vtx] at ({60*\k}:1.2) {};}
  \node at (0,-2.1) {\small (a) first order};
  \draw[-{Stealth[length=2.5mm]}, line width=0.6pt] (2.2,0) -- (3.5,0);
  \node[above] at (2.85,0.05) {\small $b$ ultralocal};
  \begin{scope}[xshift=5.9cm]
    \draw[vec] (0,0) circle (1.2);
    \foreach \an in {30,150,270}{\node[bgd] at (\an:1.2) {}; \node at (\an:1.6) {\small $\bar F$};}
    \foreach \an in {90,210,330}{\node[vtx] at (\an:1.2) {};}
    \node[above] at (90:1.25) {\small $\tfrac12\K^{\T}\K$};
    \node at (0,-2.1) {\small (b) second order};
  \end{scope}
\end{tikzpicture}
\caption{The same collapse with three insertions of the background field strength. (a) In the first-order ring each $a\,a\,\bar F$ vertex is separated from the next by a $b$ segment joining two mixing vertices. (b) Each $b$ segment shrinks to a point, which is the contact vertex $\frac12\K^{\T}\K$ of the second-order ring. The two rings coincide diagram by diagram.}
\label{fig:rings3}
\end{figure}
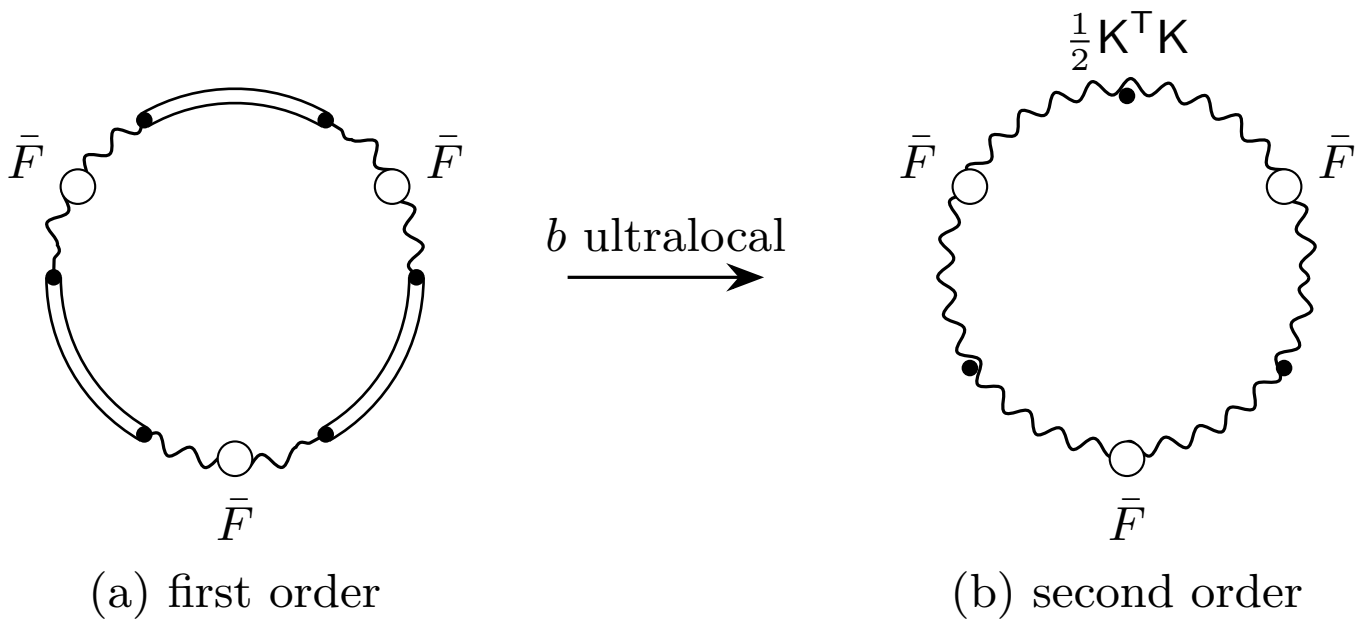

The Feynman rules of the quadratic fluctuation theory are shown in figure~\ref{fig:rules}: a constant $b$ propagator, the $b$--$a$ mixing vertex, which contains the background connection through $\Db$, and the $a\,a\,\Fb$ vertex from $\Bb^{\rm cl}\cdot G$. By~\eqref{eq:noverlap} there is no $b$--$\eta$ or $b$--$\chi$ vertex, and by~\eqref{eq:LBexp} there is no vertex with two $b$ lines and a background field. The only closed $b$ loop without a mixing vertex is the free one, which closes at a single point (figure~\ref{fig:bloops}) and contributes the constant~\eqref{eq:trlnbb}. The collapse works for any number of insertions, and figure~\ref{fig:rings3} shows the case of three, where the three contact vertices $\frac12\K^{\T}\K$ of the second-order ring appear one for each pair of neighbouring mixing vertices.

\begin{figure}[!htbp]
\centering
\begin{tikzpicture}
  \draw[aux] (0,0) -- (2.2,0);
  \node[above] at (1.1,0.1) {\small $\dfrac{2}{\gH^2}\,\delta^{ij}\one\,\delta^D(x-y)$};
  \node[below] at (1.1,-0.15) {\small (i) $b$ propagator};
  \begin{scope}[xshift=4.9cm]
    \draw[aux] (0,0) -- (1.1,0);
    \node[vtx] at (1.1,0) {};
    \draw[vec] (1.1,0) -- (2.4,0);
    \node[above] at (1.1,0.12) {\small $\propto\gH\,\bar D_{[\mu}\delta_{\nu]\rho}$};
    \node[below] at (1.2,-0.15) {\small (ii) $b$--$a$ mixing};
    \node[left] at (0,0) {$b$};
    \node[right] at (2.4,0) {$a$};
  \end{scope}
  \begin{scope}[xshift=9.9cm]
    \draw[vec] (0,0) -- (1.0,0);
    \draw[vec] (1.0,0) -- (2.3,0);
    \node[vtx] at (1.0,0) {};
    \node[above] at (1.0,0.12) {\small $\propto\gH f^{ijk}\bar F^{k}_{\mu\nu}$};
    \node[below] at (1.1,-0.15) {\small (iii) $a\,a\,\bar F$};
    \node[left] at (0,0) {$a$};
    \node[right] at (2.3,0) {$a$};
  \end{scope}
\end{tikzpicture}
\caption{Feynman rules of the quadratic fluctuation theory in the first-order formulation (Euclidean, up to normalization). (i) The $b$ propagator is a constant, proportional to $\delta^D(x-y)$. (ii) The only vertex of $b$ is the mixing with the vector fluctuation, from $\frac{i\gH}{2}b\cdot K$; the background connection enters through $\bar D$. (iii) The cubic vertex $\Bb^{\rm cl}\cdot G$ evaluated on the section gives an $a\,a\,\bar F$ vertex. There is no $b$--$\eta$ or $b$--$\chi$ vertex by~\eqref{eq:noverlap}, and no vertex with two $b$ lines and a background field.}
\label{fig:rules}
\end{figure}
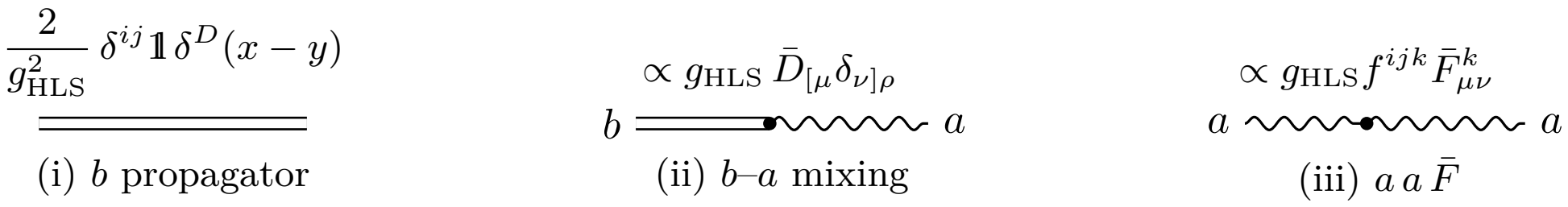

\begin{figure}[!htbp]
\centering
\begin{tikzpicture}
  \draw[aux] (0,0) circle (0.62);
  \node at (0,-1.15) {\small (a) $\propto\delta^D(0)$};
  \begin{scope}[xshift=4.2cm]
    \node[bgd] (bb) at (-1.0,0) {};
    \node[above] at (-1.0,0.12) {$\Bb$};
    \coordinate (end) at (1.0,0);
    \draw[aux] (bb) -- (end);
    \draw[line width=0.9pt] ($(end)+(-0.13,-0.13)$) -- ($(end)+(0.13,0.13)$);
    \draw[line width=0.9pt] ($(end)+(-0.13,0.13)$) -- ($(end)+(0.13,-0.13)$);
    \node at (0,-1.15) {\small (b) removed by~\eqref{eq:section}};
  \end{scope}
\end{tikzpicture}
\caption{Why the auxiliary tensor contributes only a constant at one loop. (a) The $b$ propagator~\eqref{eq:Bpropx} is proportional to $\delta^D(x-y)$, and no vertex couples two $b$ lines to the background, so the only closed $b$ loop is the free one: a single factor of $\delta^D(0)$ times the volume. (b) The only diagram in which a single $b$ line attaches to the background is removed by the tadpole-free section~\eqref{eq:section}. At one loop $b$ therefore appears only as the internal line of the Schur reduction in figure~\ref{fig:schur}.}
\label{fig:bloops}
\end{figure}
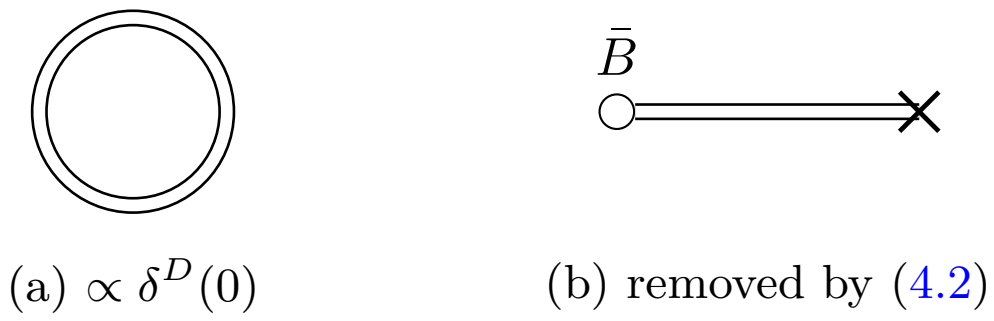

\section{Worked heat-kernel example: the \texorpdfstring{$\bar F^2$}{F2} pole}
\label{app:heat}

We consider the $\Fb^2$ pole in $D=4-\epsilon$ at $\zeta=1$. There~\eqref{eq:D2aa} is of Laplace type with $(E_aa)_\nu=-m_A^2a_\nu-2i\gH[\Fb_{\nu\mu},a^\mu]$, and the bundle curvature is $\Omega_{\mu\nu}=-i\gH\,\ad\Fb_{\mu\nu}$. Let $C_A$ be defined by $f^{ikl}f^{jkl}=C_A\delta^{ij}$, so that $\tr_{\rm ad}(\ad X\,\ad X)=C_AX^iX^i$. The $\Fb^2$ part of $\tr\,a_2$ in~\eqref{eq:heat} then receives the following contributions.

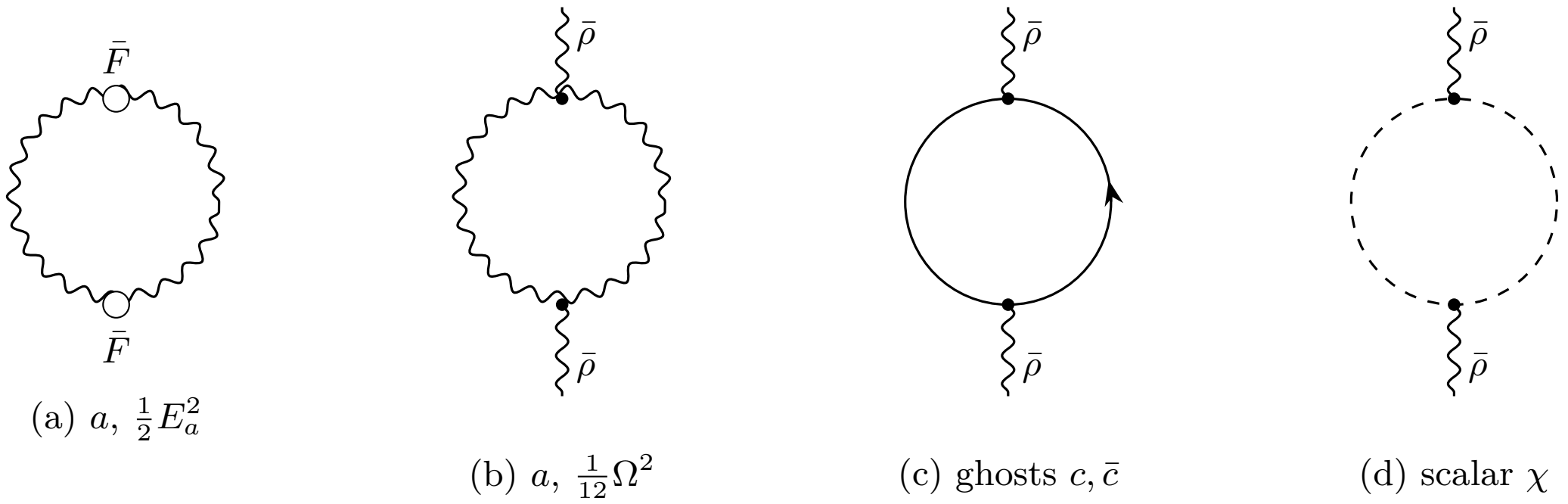
\begin{figure}[!htbp]
\centering
\begin{tikzpicture}
  \draw[vec] (0,0) circle (0.9);
  \node[bgd] at (90:0.9) {}; \node[bgd] at (-90:0.9) {};
  \node[above] at (90:1.0) {\small $\bar F$}; \node[below] at (-90:1.0) {\small $\bar F$};
  \node at (0,-1.9) {\small (a) $a$, $\tfrac12E_a^2$};
  \begin{scope}[xshift=3.9cm]
    \draw[vec] (0,0) circle (0.9);
    \node[vtx] at (90:0.9) {}; \node[vtx] at (-90:0.9) {};
    \draw[vec] (90:0.9) -- (90:1.7); \draw[vec] (-90:0.9) -- (-90:1.7);
    \node[right] at (90:1.45) {\small $\bar\rho$}; \node[right] at (-90:1.45) {\small $\bar\rho$};
    \node at (0,-2.4) {\small (b) $a$, $\tfrac1{12}\Omega^2$};
  \end{scope}
  \begin{scope}[xshift=7.8cm]
    \draw[line width=0.6pt] (0,0) circle (0.9);
    \draw[-{Stealth[length=2.2mm]}, line width=0.6pt] (0:0.9) arc (0:12:0.9);
    \node[vtx] at (90:0.9) {}; \node[vtx] at (-90:0.9) {};
    \draw[vec] (90:0.9) -- (90:1.7); \draw[vec] (-90:0.9) -- (-90:1.7);
    \node[right] at (90:1.45) {\small $\bar\rho$}; \node[right] at (-90:1.45) {\small $\bar\rho$};
    \node at (0,-2.4) {\small (c) ghosts $c,\bar c$};
  \end{scope}
  \begin{scope}[xshift=11.7cm]
    \draw[sca] (0,0) circle (0.9);
    \node[vtx] at (90:0.9) {}; \node[vtx] at (-90:0.9) {};
    \draw[vec] (90:0.9) -- (90:1.7); \draw[vec] (-90:0.9) -- (-90:1.7);
    \node[right] at (90:1.45) {\small $\bar\rho$}; \node[right] at (-90:1.45) {\small $\bar\rho$};
    \node at (0,-2.4) {\small (d) scalar $\chi$};
  \end{scope}
\end{tikzpicture}
\caption{One-loop diagrams that contribute to the $\bar F^2$ pole at $\zeta=1$. (a) The vector loop with two insertions of the $a\,a\,\bar F$ term in $E_a$, which gives the $\frac12E_a^2$ term of $a_2$ (the circle on the loop is the background field strength). (b) The vector loop coupled to the background connection through $\bar D$, which gives the curvature term $\frac1{12}\Omega_{\mu\nu}\Omega^{\mu\nu}$. (c) The ghost loop (solid, with an arrow) and (d) the Stueckelberg scalar loop (dashed) couple only through $\bar D$, with relative weights $-2$ and $+1$.}
\label{fig:heatdiag}
\end{figure}

For the vector block, the $\frac12E_a^2$ term involves the trace over the Lorentz index $\nu$ and over the adjoint index,
\begin{align}
  \tfrac12\tr E_a^2&=\tfrac12(2i\gH)^2\,\tr_{\rm L}\tr_{\rm ad}\big(\ad\Fb_{\nu\mu}\,\ad\Fb_{\mu\nu}\big)=\tfrac12(-4\gH^2)(-C_A)\,\Fb\cdot\Fb=2\gH^2C_A\,\Fb\cdot\Fb,\nonumber\\
  \tfrac1{12}\tr\,\Omega_{\mu\nu}\Omega^{\mu\nu}&=\tfrac1{12}\cdot4\cdot(-\gH^2)\,C_A\,\Fb\cdot\Fb=-\tfrac13\gH^2C_A\,\Fb\cdot\Fb,
  \label{eq:F2vec}
\end{align}
where the factor $4$ is the dimension of the Lorentz index. The vector block therefore gives $\frac53\gH^2C_A\,\Fb\cdot\Fb$. The ghosts count with weight $-2$ and carry no Lorentz index or $\Fb$-dependent $E$, so only the curvature term contributes, $-2\cdot\frac1{12}(-\gH^2)C_A\,\Fb\cdot\Fb=+\frac16\gH^2C_A\,\Fb\cdot\Fb$. The Stueckelberg scalar has weight $+1$ and gives $-\frac1{12}\gH^2C_A\,\Fb\cdot\Fb$. The corresponding one-loop diagrams are drawn in figure~\ref{fig:heatdiag}, the contributions are listed in table~\ref{tab:heat}, and altogether
\begin{equation}
  \Gamma^{(1)}_{\rm div}\supset-\frac1\epsilon\,\frac{1}{16\pi^2}\Big(\frac53+\frac16-\frac1{12}\Big)\gH^2C_A\int\dd^Dx\,\Fb\cdot\Fb
  =-\frac1\epsilon\,\frac{1}{16\pi^2}\,\frac74\,\gH^2C_A\int\dd^Dx\,\Fb\cdot\Fb.
  \label{eq:F2pole}
\end{equation}

\begin{table}[!htbp]
\centering
\renewcommand{\arraystretch}{1.5}
\begin{tabular}{lcc}
\hline
Contribution & Weight & Coefficient of $\gH^2C_A\,\Fb\cdot\Fb$\\
\hline
Vector, $\frac12E_a^2$ & $+1$ & $+2$\\
Vector, $\frac1{12}\Omega_{\mu\nu}\Omega^{\mu\nu}$ & $+1$ & $-\frac13$\\
Ghosts $c,\bar c$ & $-2$ & $+\frac16$\\
Stueckelberg scalar $\chi$ & $+1$ & $-\frac1{12}$\\
\hline
Total & & $\frac74$\\
\hline
\end{tabular}
\caption{Contributions to the $\Fb^2$ coefficient of $\tr\,a_2$ at $\zeta=1$ in $D=4-\epsilon$, before the overall factor $-\frac1\epsilon\frac1{16\pi^2}$. The Goldstone block adds coset-dependent terms that are not shown, and all entries are identical in the two formulations by~\eqref{eq:opid}.}
\label{tab:heat}
\end{table}

\FloatBarrier
\bibliographystyle{JHEP}
\bibliography{refs}

@article{Coleman:1969sm,
  doi     = {10.1103/PhysRev.177.2239},
  author  = {Coleman, S. R. and Wess, J. and Zumino, B.},
  title   = {Structure of phenomenological {L}agrangians. {I}},
  journal = {Phys. Rev.},
  volume  = {177},
  year    = {1969},
  pages   = {2239}
}

@article{Callan:1969sn,
  doi     = {10.1103/PhysRev.177.2247},
  author  = {Callan, C. G. and Coleman, S. R. and Wess, J. and Zumino, B.},
  title   = {Structure of phenomenological {L}agrangians. {II}},
  journal = {Phys. Rev.},
  volume  = {177},
  year    = {1969},
  pages   = {2247}
}

@article{Weinberg:1978kz,
  doi     = {10.1016/0378-4371(79)90223-1},
  author  = {Weinberg, S.},
  title   = {Phenomenological {L}agrangians},
  journal = {Physica A},
  volume  = {96},
  year    = {1979},
  pages   = {327}
}

@article{Bando:1984ej,
  doi     = {10.1103/PhysRevLett.54.1215},
  author  = {Bando, M. and Kugo, T. and Uehara, S. and Yamawaki, K. and Yanagida, T.},
  title   = {Is the $\rho$ meson a dynamical gauge boson of hidden local symmetry?},
  journal = {Phys. Rev. Lett.},
  volume  = {54},
  year    = {1985},
  pages   = {1215}
}

@article{Bando:1985rf,
  doi     = {10.1016/0550-3213(85)90647-9},
  author  = {Bando, M. and Kugo, T. and Yamawaki, K.},
  title   = {On the vector mesons as dynamical gauge bosons of hidden local symmetries},
  journal = {Nucl. Phys. B},
  volume  = {259},
  year    = {1985},
  pages   = {493}
}

@article{Bando:1987br,
  doi     = {10.1016/0370-1573(88)90019-1},
  author  = {Bando, M. and Kugo, T. and Yamawaki, K.},
  title   = {Nonlinear realization and hidden local symmetries},
  journal = {Phys. Rept.},
  volume  = {164},
  year    = {1988},
  pages   = {217}
}

@article{Harada:2003jx,
  doi     = {10.1016/S0370-1573(03)00139-X},
  author  = {Harada, M. and Yamawaki, K.},
  title   = {Hidden local symmetry at loop: a new perspective of composite gauge boson and chiral phase transition},
  journal = {Phys. Rept.},
  volume  = {381},
  year    = {2003},
  pages   = {1},
  eprint  = {hep-ph/0302103},
  archivePrefix = {arXiv}
}

@article{Harada:1992np,
  doi     = {10.1016/0370-2693(92)91084-M},
  author  = {Harada, M. and Yamawaki, K.},
  title   = {Hidden local symmetry at one loop},
  journal = {Phys. Lett. B},
  volume  = {297},
  year    = {1992},
  pages   = {151},
  eprint  = {hep-ph/9210208},
  archivePrefix = {arXiv}
}

@article{Tanabashi:1993sr,
  doi     = {10.1016/0370-2693(93)91040-T},
  author  = {Tanabashi, M.},
  title   = {Chiral perturbation to one loop including the $\rho$ meson},
  journal = {Phys. Lett. B},
  volume  = {316},
  year    = {1993},
  pages   = {534},
  eprint  = {hep-ph/9306237},
  archivePrefix = {arXiv}
}

@article{Harada:2000kb,
  doi     = {10.1103/PhysRevD.64.014023},
  author  = {Harada, M. and Yamawaki, K.},
  title   = {Wilsonian matching of effective field theory with underlying {QCD}},
  journal = {Phys. Rev. D},
  volume  = {64},
  year    = {2001},
  pages   = {014023},
  eprint  = {hep-ph/0009163},
  archivePrefix = {arXiv}
}

@article{Halpern:1977fw,
  doi     = {10.1103/PhysRevD.16.1798},
  author  = {Halpern, M. B.},
  title   = {Field-strength formulation of quantum chromodynamics},
  journal = {Phys. Rev. D},
  volume  = {16},
  year    = {1977},
  pages   = {1798}
}

@article{Halpern:1978ik,
  doi     = {10.1103/PhysRevD.19.517},
  author  = {Halpern, M. B.},
  title   = {Field strength and dual variable formulations of gauge theory},
  journal = {Phys. Rev. D},
  volume  = {19},
  year    = {1979},
  pages   = {517}
}

@article{Freedman:1980us,
  doi     = {10.1016/0550-3213(81)90392-8},
  author  = {Freedman, D. Z. and Townsend, P. K.},
  title   = {Antisymmetric tensor gauge theories and nonlinear sigma models},
  journal = {Nucl. Phys. B},
  volume  = {177},
  year    = {1981},
  pages   = {282}
}

@article{Brandt:2015nxa,
  doi     = {10.1103/PhysRevD.91.105006},
  author  = {Brandt, F. T. and McKeon, D. G. C.},
  title   = {Perturbative calculations with the first order form of gauge theories},
  journal = {Phys. Rev. D},
  volume  = {91},
  year    = {2015},
  pages   = {105006},
  eprint  = {1503.02598},
  archivePrefix = {arXiv}
}

@article{Brandt:2018wxe,
  doi     = {10.1016/j.aop.2019.167932},
  author  = {Brandt, F. T. and Frenkel, J. and McKeon, D. G. C.},
  title   = {First order formulation of the {Y}ang--{M}ills theory in a background field},
  journal = {Annals Phys.},
  volume  = {409},
  year    = {2019},
  pages   = {167932},
  eprint  = {1810.10672},
  archivePrefix = {arXiv}
}

@article{McKeon:2020lqu,
  doi     = {10.1103/PhysRevD.101.085013},
  author  = {McKeon, D. G. C. and Brandt, F. T. and Frenkel, J. and Martins-Filho, S.},
  title   = {Consistency conditions for the first-order formulation of {Y}ang--{M}ills theory},
  journal = {Phys. Rev. D},
  volume  = {101},
  year    = {2020},
  pages   = {085013},
  eprint  = {2003.06819},
  archivePrefix = {arXiv}
}

@article{Ecker:1988te,
  doi     = {10.1016/0550-3213(89)90346-5},
  author  = {Ecker, G. and Gasser, J. and Pich, A. and de Rafael, E.},
  title   = {The role of resonances in chiral perturbation theory},
  journal = {Nucl. Phys. B},
  volume  = {321},
  year    = {1989},
  pages   = {311}
}

@article{Ecker:1989yg,
  doi     = {10.1016/0370-2693(89)91627-4},
  author  = {Ecker, G. and Gasser, J. and Leutwyler, H. and Pich, A. and de Rafael, E.},
  title   = {Chiral {L}agrangians for massive spin-1 fields},
  journal = {Phys. Lett. B},
  volume  = {223},
  year    = {1989},
  pages   = {425}
}

@article{Kampf:2006yf,
  doi     = {10.1140/epjc/s10052-006-0171-9},
  author  = {Kampf, K. and Novotn\'y, J. and Trnka, J.},
  title   = {On different {L}agrangian formalisms for vector resonances within chiral perturbation theory},
  journal = {Eur. Phys. J. C},
  volume  = {50},
  year    = {2007},
  pages   = {385},
  eprint  = {hep-ph/0608051},
  archivePrefix = {arXiv}
}

@article{Horowitz:1989ng,
  doi     = {10.1007/BF01218410},
  author  = {Horowitz, G. T.},
  title   = {Exactly soluble diffeomorphism invariant theories},
  journal = {Commun. Math. Phys.},
  volume  = {125},
  year    = {1989},
  pages   = {417}
}

@article{Birmingham:1991ty,
  doi     = {10.1016/0370-1573(91)90117-5},
  author  = {Birmingham, D. and Blau, M. and Rakowski, M. and Thompson, G.},
  title   = {Topological field theory},
  journal = {Phys. Rept.},
  volume  = {209},
  year    = {1991},
  pages   = {129}
}

@article{Honerkamp:1971xtx,
  doi     = {10.1103/PhysRevD.3.1996},
  author  = {Honerkamp, J. and Meetz, K.},
  title   = {Chiral-invariant perturbation theory},
  journal = {Phys. Rev. D},
  volume  = {3},
  year    = {1971},
  pages   = {1996}
}

@article{AlvarezGaume:1981hn,
  doi     = {10.1016/0003-4916(81)90006-3},
  author  = {Alvarez-Gaum\'e, L. and Freedman, D. Z. and Mukhi, S.},
  title   = {The background field method and the ultraviolet structure of the supersymmetric nonlinear sigma model},
  journal = {Annals Phys.},
  volume  = {134},
  year    = {1981},
  pages   = {85}
}

@article{Ruegg:2003ps,
  doi     = {10.1142/S0217751X04019755},
  author  = {Ruegg, H. and Ruiz-Altaba, M.},
  title   = {The {S}tueckelberg field},
  journal = {Int. J. Mod. Phys. A},
  volume  = {19},
  year    = {2004},
  pages   = {3265},
  eprint  = {hep-th/0304245},
  archivePrefix = {arXiv}
}

@article{tHooft:1971qjg,
  doi     = {10.1016/0550-3213(71)90139-8},
  author  = {'t Hooft, G.},
  title   = {Renormalizable {L}agrangians for massive {Y}ang--{M}ills fields},
  journal = {Nucl. Phys. B},
  volume  = {35},
  year    = {1971},
  pages   = {167}
}

@article{Fujikawa:1972fe,
  doi     = {10.1103/PhysRevD.6.2923},
  author  = {Fujikawa, K. and Lee, B. W. and Sanda, A. I.},
  title   = {Generalized renormalizable gauge formulation of spontaneously broken gauge theories},
  journal = {Phys. Rev. D},
  volume  = {6},
  year    = {1972},
  pages   = {2923}
}

@article{Abbott:1980hw,
  doi     = {10.1016/0550-3213(81)90371-0},
  author  = {Abbott, L. F.},
  title   = {The background field method beyond one loop},
  journal = {Nucl. Phys. B},
  volume  = {185},
  year    = {1981},
  pages   = {189}
}

@article{Faddeev:1967fc,
  doi     = {10.1016/0370-2693(67)90067-6},
  author  = {Faddeev, L. D. and Popov, V. N.},
  title   = {{F}eynman diagrams for the {Y}ang--{M}ills field},
  journal = {Phys. Lett. B},
  volume  = {25},
  year    = {1967},
  pages   = {29}
}

@article{tHooft:1972tcz,
  doi     = {10.1016/0550-3213(72)90279-9},
  author  = {'t Hooft, G. and Veltman, M. J. G.},
  title   = {Regularization and renormalization of gauge fields},
  journal = {Nucl. Phys. B},
  volume  = {44},
  year    = {1972},
  pages   = {189}
}

@article{Kalb:1974yc,
  doi     = {10.1103/PhysRevD.9.2273},
  author  = {Kalb, M. and Ramond, P.},
  title   = {Classical direct interstring action},
  journal = {Phys. Rev. D},
  volume  = {9},
  year    = {1974},
  pages   = {2273}
}

@article{Vassilevich:2003xt,
  doi     = {10.1016/j.physrep.2003.09.002},
  author  = {Vassilevich, D. V.},
  title   = {Heat kernel expansion: user's manual},
  journal = {Phys. Rept.},
  volume  = {388},
  year    = {2003},
  pages   = {279},
  eprint  = {hep-th/0306138},
  archivePrefix = {arXiv}
}

@article{Appelquist:1974tg,
  doi     = {10.1103/PhysRevD.11.2856},
  author  = {Appelquist, T. and Carazzone, J.},
  title   = {Infrared singularities and massive fields},
  journal = {Phys. Rev. D},
  volume  = {11},
  year    = {1975},
  pages   = {2856}
}

@article{Faddeev:1988qp,
  author = {Faddeev, L. and Jackiw, R.},
  title = {Hamiltonian reduction of unconstrained and constrained systems},
  journal = {Phys. Rev. Lett.},
  volume = {60},
  year = {1988},
  pages = {1692},
  doi = {10.1103/PhysRevLett.60.1692}
}

@article{Palatini:1919,
  author = {Palatini, A.},
  title = {{Deduzione invariantiva delle equazioni gravitazionali dal principio di Hamilton}},
  journal = {Rend. Circ. Mat. Palermo},
  volume = {43},
  year = {1919},
  pages = {203}
}

@article{Cartan:1922,
  author = {Cartan, E.},
  title = {{Sur une g\'en\'eralisation de la notion de courbure de Riemann et les espaces \`a torsion}},
  journal = {C. R. Acad. Sci. (Paris)},
  volume = {174},
  year = {1922},
  pages = {593}
}

@article{Hehl:1976,
  author = {Hehl, F. W. and von der Heyde, P. and Kerlick, G. D. and Nester, J. M.},
  title = {General relativity with spin and torsion: foundations and prospects},
  journal = {Rev. Mod. Phys.},
  volume = {48},
  year = {1976},
  pages = {393},
  doi = {10.1103/RevModPhys.48.393}
}

@article{Yang:1954ek,
  author = {Yang, C. N. and Mills, R. L.},
  title = {Conservation of isotopic spin and isotopic gauge invariance},
  journal = {Phys. Rev.},
  volume = {96},
  year = {1954},
  pages = {191},
  doi = {10.1103/PhysRev.96.191}
}

@article{Brandt:2016,
  author = {Brandt, F. T. and McKeon, D. G. C.},
  title = {Radiative corrections and the {P}alatini action},
  journal = {Phys. Rev. D},
  volume = {93},
  year = {2016},
  pages = {105037},
  eprint = {1601.04944},
  archivePrefix = {arXiv},
  primaryClass = {hep-th}
}

@article{Brandt:2020sg,
  author = {Brandt, F. T. and Frenkel, J. and Martins-Filho, S. and McKeon, D. G. C.},
  title = {Structural identities in the first order formulation of quantum gravity},
  journal = {Phys. Rev. D},
  volume = {102},
  year = {2020},
  pages = {045013},
  eprint = {2007.04841},
  archivePrefix = {arXiv},
  primaryClass = {hep-th}
}

@article{Brandt:2021,
  author = {Brandt, F. T. and Frenkel, J. and Martins-Filho, S. and McKeon, D. G. C.},
  title = {On restricting first order form of gauge theories to one-loop order},
  journal = {Annals Phys.},
  volume = {427},
  year = {2021},
  pages = {168426},
  eprint = {2009.09553},
  archivePrefix = {arXiv},
  primaryClass = {hep-th}
}

@article{Frenkel:2017,
  author = {Frenkel, J. and Taylor, J. C.},
  title = {{BRST} renormalization of the first order {Y}ang--{M}ills theory},
  journal = {Annals Phys.},
  volume = {387},
  year = {2017},
  pages = {1},
  doi = {10.1016/j.aop.2017.10.002},
  eprint = {1703.10394},
  archivePrefix = {arXiv},
  primaryClass = {hep-th}
}

@article{Brandt:2024ecq,
  author = {Brandt, F. T. and Frenkel, J. and Martins-Filho, S. and McKeon, D. G. C.},
  title = {Quantization of {E}instein--{C}artan theory in the first order form},
  journal = {Annals Phys.},
  volume = {462},
  year = {2024},
  pages = {169607},
  eprint = {2401.16343},
  archivePrefix = {arXiv},
  primaryClass = {hep-th}
}

@article{Brandt:2024ren,
  author = {Brandt, F. T. and Frenkel, J. and Martins-Filho, S. and McKeon, D. G. C.},
  title = {Renormalization of the {E}instein--{C}artan theory in first-order form},
  journal = {Annals Phys.},
  volume = {470},
  year = {2024},
  pages = {169801},
  doi = {10.1016/j.aop.2024.169801},
  eprint = {2409.10493},
  archivePrefix = {arXiv},
  primaryClass = {hep-th}
}

@article{Brandt:2025eq,
  author = {Brandt, F. T. and Frenkel, J. and Martins-Filho, S. and McKeon, D. G. C.},
  title = {Equivalence of first and second order formulations of the {E}instein--{H}ilbert theory},
  year = {2025},
  eprint = {2510.17615},
  archivePrefix = {arXiv},
  primaryClass = {hep-th}
}

@article{MartinsFilho:2026,
  author = {Martins-Filho, S.},
  title = {Covariant quantization of the {E}instein--{H}ilbert theory in first-order form},
  year = {2026},
  eprint = {2604.25117},
  archivePrefix = {arXiv},
  primaryClass = {hep-th}
}

@article{DeWitt:1967ub,
  author = {DeWitt, B. S.},
  title = {Quantum theory of gravity. {II}. {T}he manifestly covariant theory},
  journal = {Phys. Rev.},
  volume = {162},
  year = {1967},
  pages = {1195},
  doi = {10.1103/PhysRev.162.1195}
}

@article{Abbott:1982jf,
  author = {Abbott, L. F.},
  title = {Introduction to the background field method},
  journal = {Acta Phys. Polon. B},
  volume = {13},
  year = {1982},
  pages = {33}
}

@article{Rigouzzo:2022,
  author  = {Rigouzzo, C. and Zell, S.},
  title   = {Coupling metric-affine gravity to a {H}iggs-like scalar field},
  journal = {Phys. Rev. D},
  volume  = {106},
  year    = {2022},
  pages   = {024015},
  eprint  = {2204.03003},
  archivePrefix = {arXiv}
}

@article{Buchbinder:1985,
  author  = {Buchbinder, I. L. and Shapiro, I. L.},
  title   = {One loop counterterms derivation in the first order quantum gravity formalism},
  journal = {Acta Phys. Polon. B},
  volume  = {16},
  year    = {1985},
  pages   = {103}
}

@article{Alvarez:2017,
  author = {Alvarez, E. and Anero, J. and Santos-Garcia, R.},
  title = {One-loop divergences in first order {E}instein--{H}ilbert gravity},
  eprint = {1706.02622},
  archivePrefix = {arXiv},
  primaryClass = {hep-th}
}

@article{Kalmykov:1995,
  author  = {Kalmykov, M. Yu. and Pronin, P. I.},
  title   = {Ambiguity of the one-loop calculations in a nonrenormalizable quantum gravity},
  journal = {Gen. Rel. Grav.},
  volume  = {27},
  year    = {1995},
  pages   = {873},
  eprint  = {hep-th/9503215},
  archivePrefix = {arXiv}
}

@article{Goncalves:2018,
  author  = {Gon{\c c}alves, J. D. and de Paula Netto, T. and Shapiro, I. L.},
  title   = {Gauge and parametrization ambiguity in quantum gravity},
  journal = {Phys. Rev. D},
  volume  = {97},
  year    = {2018},
  pages   = {026015},
  eprint  = {1712.03338},
  archivePrefix = {arXiv}
}

@article{Lavrov:2019,
  author  = {Lavrov, P. M. and Shapiro, I. L.},
  title   = {Gauge invariant renormalizability of quantum gravity},
  journal = {Phys. Rev. D},
  volume  = {100},
  year    = {2019},
  pages   = {026018},
  eprint  = {1902.04687},
  archivePrefix = {arXiv}
}

@article{Lavrov:2021,
  author  = {Lavrov, P. M.},
  title   = {Covariant quantization of {Y}ang--{M}ills theory in the first order formalism},
  journal = {Phys. Lett. B},
  volume  = {816},
  year    = {2021},
  pages   = {136182},
  eprint  = {2101.06868},
  archivePrefix = {arXiv}
}

\end{document}